\documentclass[12pt]{article}      
\usepackage[top=1in, bottom=1in, left=1in, right=1in]{geometry}
\usepackage{graphicx}
\usepackage{fontspec}
\usepackage{authblk}
\usepackage{natbib}
\usepackage{bm}
\usepackage{booktabs}
\usepackage{tikz}
\usepackage{enumerate}
\usepackage{longtable}
\usepackage{array}         
\usepackage{caption} 
\usepackage{siunitx}       
\usepackage{supertabular}
\usepackage[hidelinks]{hyperref}

\usepackage{pdflscape}
\usepackage{amssymb}\usepackage{amsmath,amsthm}
\usepackage{amsmath} \usepackage{multirow}
\usepackage{tikz}

\usepackage{makecell}
\numberwithin{equation}{section} 
\usepackage{amscd,epstopdf}
\usepackage{graphicx}\usepackage{multirow}
\usepackage{float}
\usepackage{subfigure}%\captionsetup{compatibility=false}
\usepackage{tikz}
\usepackage{afterpage} \usepackage{rotating}
\usepackage{booktabs}
\usepackage{algorithm}
\usepackage{algorithmic}
\usepackage{tabularx}
\usepackage{rotating} 
\usepackage{dcolumn}\newcolumntype{d}[1]{D{.}{.}{#1}}
\usepackage{threeparttable}
\newcommand{\Rmnum}[1]{\uppercase\expandafter{\romannumeral #1}}
\newtheorem{thm}{Theorem}[section]
\newtheorem{proposition}[thm]{Proposition}

\newtheorem{remark}{Remark}

\usepackage{setspace}
\begin{document}	
	
	\title{\vspace{-1cm} 
   Copula-Based Dependent Censoring with a Partially Activated
  Marshall--Olkin Common Shock	}

	\author{Meng Chen}
	%\author[1]{XXX}

	\author{Wenhao Gui\thanks{Email address of correspondence: whgui@bjtu.edu.cn}}
	%\author[1]{XXX\thanks{Email address of correspondence: XXXX}}
	\affil{{\footnotesize School of Mathematics and Statistics, Beijing Jiaotong University, Beijing 100044, China}}

	\renewcommand\Authands{ and }
    \date{}
	\maketitle
\vspace{-1.5cm} 
\begin{abstract}  
 	We propose a partially activated common-shock Marshall--Olkin
 	model for dependent right censoring. The model combines a
 	parametric copula for the idiosyncratic event and censoring
 	times with a common-shock mechanism that is active with an
 	unknown probability. We establish sufficient conditions under
 	which the copula association parameter, the activation
 	probability, and the shock-time distribution parameters are
 	jointly identifiable from the distribution of the censored
 	observations. These conditions are verified for several copula
 	and parametric marginal families. We develop maximum likelihood
 	estimation and establish consistency and asymptotic normality
 	under suitable regularity conditions. Under copula
 	misspecification, the corresponding results concern a
 	pseudo-true parameter, with a sandwich form for the asymptotic
 	covariance matrix. Simulations assess finite-sample estimation
 	and interval coverage, and examine sensitivity to copula
 	misspecification and common-shock activation. An application
 	to liver-transplant waiting-list data illustrates the method
 	and shows that comparable likelihoods across copula
 	specifications can accompany different estimates of the
 	latent dependence and common-shock parameters.
 	
\end{abstract}
 
\section{Introduction}
\hspace{1em}
% \iffalse
Many standard methods in survival analysis assume that the event
time \(T\) and censoring time \(C\) are independent. This assumption
may be questionable when both processes are related to a patient's
health. For example, among patients with end-stage liver disease
awaiting transplantation, greater disease severity may increase
both mortality risk and priority for transplantation. When
transplantation is treated as censoring, the event and censoring
times may therefore be dependent. Ignoring this dependence can
lead to biased survival estimates.

Accounting for dependent censoring raises a fundamental
identifiability problem: without additional restrictions,
the joint and marginal distributions of the event and
censoring times are generally not identifiable from censored
observations (\cite{tsiatis1975,bedford1997characterization}).
Early parametric approaches addressed dependent censoring
by specifying a joint distribution for the event and
censoring times, as in the bivariate Weibull model of
\citet{emoto1990weibull}. Early copula-based methods
specified the dependence structure through an assumed
copula with a fixed association parameter
(\cite{braekers2005copula,huang2008regression,chen2010semiparametric}).
The latter approach permits inference on the event-time
distribution but requires the strength of dependence to
be specified in advance.

Subsequent work has established conditions under which the
copula association parameter and the marginal distributions
are jointly identifiable from censored observations.
\cite{deresa2020flexible} proposed a flexible parametric
transformation model and established identifiability of the
association parameter. \cite{czado2023dependent} gave sufficient
conditions for identifying both the dependence parameter and
the marginal distributions under parametric copula and marginal
specifications. In a semiparametric setting,
\cite{deresa2024copula} combined a parametric copula with a Cox
proportional hazards model for the event time and a parametric
model for the censoring time. More recently,
\cite{delhelle2025copula} established identification and estimation
results for parametric mixture cure models under dependent
censoring. These developments allow the marginal distributions
and their dependence to be estimated jointly under suitable
model restrictions.
 
Dependence between the event and censoring times can arise when
a common shock affects both processes. The Marshall--Olkin (MO) model captures this mechanism by
combining idiosyncratic shocks with a common shock that can
terminate both processes simultaneously.
 The classical bivariate MO shock model, introduced by \cite{marshall1967}, is defined through
 \begin{equation}\label{MO}
 	 T=\min(X_1,X_3),\qquad C=\min(X_2,X_3),
 \end{equation}
 where \(X_1,X_2\), and \(X_3\) are mutually independent and exponentially distributed. Here, \(X_1\) and \(X_2\) represent the idiosyncratic event and censoring times, respectively, while \(X_3\) denotes the arrival time of a common shock affecting both processes.  
 \cite{li2011generalized} generalized the MO model
 by allowing nonnegative continuous shock times while retaining
 their mutual independence. Subsequent work developed inference
 for MO bivariate Weibull models
 (\cite {samanta2021bayesian}),   and an
 MO bivariate Burr-XII model under complex censoring
 (\cite {tian2024statistical}).
 \cite{PintoKolev2015} introduced the extended generalized
 Marshall--Olkin (EGMO) model by allowing the idiosyncratic shock
 times \(X_1\) and \(X_2\) to be dependent, while keeping \(X_3\)
 independent of \((X_1,X_2)\). \cite{gobbi2021ryu} subsequently
 developed a Ryu-type extension incorporating implicit shocks,
 with applications to joint-life insurance.
 
For dependent right censoring, \citet{davarzani2010bayesian}
developed classical and Bayesian estimators under the MO
bivariate exponential (MOBE) model.
\citet{davarzani2015dependent} considered paired lifetimes
sharing a dependent right-censoring time under an MO multivariate
Weibull model and derived likelihood and Bayesian estimators.
Under the MOBE model, \citet{davarzani2019inference} studied
dependent left censoring, developing Bayesian procedures
and an expectation--conditional maximization algorithm
for maximum likelihood estimation.

More recently, \citet{helali2026extended} studied the EGMO model under  dependent
censoring  and developed
Bernstein-polynomial estimators of the marginal and joint
survival functions.
In this model, the common-shock mechanism remains fully active.
 We extend this construction in two respects. First, we specify
 a parametric copula for the idiosyncratic shock times \(X_1\)
 and \(X_2\). The copula family is specified, but its association
 parameter is not fixed in advance. This differs from a copula
 specified directly for \(T\) and \(C\), as in
 \cite{czado2023dependent}: the common shock provides a further
 source of dependence between \(T\) and \(C\). Second, we allow
 the common-shock mechanism to be active with probability \(p\).
 The resulting partially activated common-shock Marshall--Olkin
 (PCSMO) model thus accommodates dependence between the
 idiosyncratic shocks and variation in whether the common-shock
 channel is active.
 
To establish identifiability, we specify parametric families
for the shock-time distributions while leaving the copula
association parameter unknown. We derive sufficient conditions
under which the censored observations jointly identify this
parameter, the common-shock activation probability \(p\), and
the remaining model parameters. For the copula families
considered, the additional distributional restriction concerns
\(X_2\) and is satisfied by several commonly used families.
The distributions of \(X_1\) and \(X_3\) may be chosen from
any identifiable proper parametric families satisfying the
basic model assumptions. We then develop maximum likelihood
inference under correct specification and copula misspecification.

The remainder of the paper is organized as follows. Section~2 introduces the PCSMO model and its distributional properties. Section~3 establishes identifiability, and Section~4 develops maximum likelihood estimation and asymptotic theory. Section~5 presents simulation results, followed by a real-data application in Section~6.

 %\fi
  
  \section{The  Model }
  \hspace{1em}
 Let \(X_1\) and \(X_2\) denote the nonnegative idiosyncratic event
 and censoring times, respectively, and allow them to be dependent.
 Let \(X_3^*\in[0,+\infty]\) denote a common-shock time independent
 of \((X_1,X_2)\). The common-shock mechanism is activated with
 probability \(p=P(X_3^*<+\infty)\in(0,1)\), while
 \(X_3^*=+\infty\) represents nonactivation.
 The event time \(T\) and censoring time \(C\) are defined by
 \begin{equation}\label{eq:pamo-model}
 	T=\min(X_1,X_3^*),
 	\qquad
 	C=\min(X_2,X_3^*).
 \end{equation}
 Under right censoring, the observed data consist of
 \begin{equation}\label{eq:observed-data}
 	Y=\min(T,C),
 	\qquad
 	\Delta=I(T\leq C),
 \end{equation}
 with ties recorded as events.

 Conditional on activation, \(X_3^*\) has the same distribution as
 a proper, absolutely continuous random variable \(X_3\), with
 survival function \(S_3(\,\cdot\,;\eta_3)\), distribution function
 \(F_3(\,\cdot\,;\eta_3)\), and density \(f_3(\,\cdot\,;\eta_3)\).
 Thus,
 \(S_3(t;\eta_3)
 =P(X_3^*>t\mid X_3^*<+\infty)\), \(t\geq0\),
 where \(\eta_3\in\Theta_3\subset\mathbb R^{d_3}\),
 \(d_3\) is a fixed positive integer, and \(\Theta_3\) is open.
  By the law of total probability, the defective survival function of
  \(X_3^*\) is
  \begin{equation}\label{eq:defective-shock-survival}
  	S_3^*(t;p,\eta_3)=
  	1-p+pS_3(t;\eta_3),
  	\qquad t\geq0.
  \end{equation}
  Consequently, \(X_3^*\) assigns probability mass \(1-p\) to
  \(+\infty\), and its subdensity on \((0,\infty)\) is
  $
  f_3^*(t;p,\eta_3)=pf_3(t;\eta_3).$
  A common shock occurring before both idiosyncratic times
  yields \(T=C=X_3^*\).

For \(j=1,2\), assume that \(X_j\) is absolutely continuous
with proper distribution function \(F_{j,\eta_j}\)
and density \(f_{j,\eta_j}\).
  For each \(j\), the marginal family is specified in advance, with
  \(\eta_j\in\Theta_j\subset\mathbb R^{d_j}\), where \(d_j\) is a
  fixed positive integer and \(\Theta_j\) is open.
  For every admissible \(\eta_j\), assume that
  \(F_{j,\eta_j}(0)=0\), that \(F_{j,\eta_j}\) is continuously
  differentiable on \((0,\infty)\), and that
  \(0<F_{j,\eta_j}(t)<1\) for every finite \(t>0\).
Write \(F_j=F_{j,\eta_j}\), \(f_j=f_{j,\eta_j}\),
and \(S_j=1-F_j\), \(j=1,2\).
  Their joint distribution is specified by a parametric copula
  \(\mathcal{C}_\alpha\), with associated survival copula
  $
  \bar {\mathcal{C}}_\alpha(u,v)$.
  Hence,
  \begin{equation}\label{eq:joint-copula}
  	S_{12}(t,c)
  	=
  	\bar {\mathcal{C}}_\alpha\{S_1(t),S_2(c)\}
  	=
  	1-F_1(t)-F_2(c)
  	+{\mathcal{C}}_\alpha\{F_1(t),F_2(c)\},
  	\qquad t,c\geq0.
  \end{equation}
  The parameter \(\alpha\) characterizes their dependence.
  We assume that \((X_1,X_2)\) is absolutely continuous and that
  \(\mathcal C_\alpha\) has continuous first-order partial derivatives
  on \((0,1)^2\). For \(0<u,v<1\), write
 $
  \mathcal C_{1\mid2,\alpha}(u\mid v)
  =\frac{\partial}{\partial v}\mathcal C_\alpha(u,v),
  \mathcal C_{2\mid1,\alpha}(v\mid u)
  =\frac{\partial}{\partial u}\mathcal C_\alpha(u,v).
 $
For \(t,c>0\), differentiating \eqref{eq:joint-copula}
with respect to \(c\) and \(t\), respectively, yields
  \begin{align*}
  	\frac{\partial}{\partial c}S_{12}(t,c)
  	&=-f_{2}(c)
  	\left[
  	1-\mathcal C_{1\mid2,\alpha}
  	\{F_{1}(t)\mid F_{2}(c)\}
  	\right],\\
  	\frac{\partial}{\partial t}S_{12}(t,c)
  	&=-f_{1}(t)
  	\left[
  	1-\mathcal C_{2\mid1,\alpha}
  	\{F_{2}(c)\mid F_{1}(t)\}
  	\right].
  \end{align*}
  The mass \(1-p\) at \(+\infty\) represents nonactivation of the common-shock
  channel, whereas, conditional on activation, a common shock occurring before
  both idiosyncratic times yields \(T=C=X_3^*\). Thus, although \(S_3^*\) is
  defective, its mass at infinity should not be interpreted as a cure probability
  for \(T\). Since \(X_1\) is proper, \(P(T<+\infty)=1\).   
  This construction defines the partially activated common-shock
  Marshall--Olkin (PCSMO) model. Its parameter vector is
  \(\theta=(\alpha,\eta_1,\eta_2,p,\eta_3)\in\Theta\), where
  \(\Theta=\mathcal A\times\Theta_1\times\Theta_2
  \times(0,1)\times\Theta_3\).
  Here, \(\mathcal A\subset\mathbb R^{d_\alpha}\) is the admissible
  parameter set of the chosen copula family, with \(d_\alpha\)
  a fixed positive integer. The total parameter dimension is
  \(d=d_\alpha+d_1+d_2+1+d_3\).

  By the independence of \(X_3^*\) and \((X_1,X_2)\), the joint survival
  function of \((T,C)\) is
  \begin{equation}
  	\label{eq:joint-survival}
  	S_{T,C}(t,c)
  	=
  	S_{12}(t,c)S_3^*\{\max(t,c);p,\eta_3\},
  	\qquad t,c\geq0.
  \end{equation}
  The marginal survival functions are therefore
  \begin{equation}
  	\label{eq:pamo-marginals}
  	S_T(t)
  	=
  	S_1(t)S_3^*(t;p,\eta_3),
  	\qquad
  	S_C(c)
  	=
  	S_2(c)S_3^*(c;p,\eta_3),
  	\qquad t,c\geq0.
  \end{equation}
  Because \(X_1\) and \(X_2\) are proper,
  $
  0\leq S_T(t)\leq S_1(t)\to0,
  $ and $
  0\leq S_C(t)\leq S_2(t)\to0
  $
  as \(t\to\infty\). Thus, both \(T\) and \(C\) are proper.
  Since \(Y=\min(T,C)\), evaluating \eqref{eq:joint-survival} on the
  diagonal gives
  \begin{equation}
  	\label{eq:Y-survival}
  	S_Y(y)
  	=
  	P(Y>y)
  	=
  	S_{12}(y,y)S_3^*(y;p,\eta_3),
  	\qquad y\geq0.
  \end{equation}
To express the survival copula of \((T,C)\),
introduce the cumulative hazards
  $$
  \Lambda_j(x)=-\log S_j(x),\qquad j=1,2,
  \qquad
  \Lambda_3^*(x;p,\eta_3)
  =
  -\log S_3^*(x;p,\eta_3)
  $$
  
  For \(x>0\), define
  $
  \gamma_T(x)
  =
  \Lambda_3^*(x;p,\eta_3)/
  [\Lambda_1(x)+\Lambda_3^*(x;p,\eta_3)]
  $
  and
  $
  \gamma_C(x)
  =
  \Lambda_3^*(x;p,\eta_3)
  /[\Lambda_2(x)+\Lambda_3^*(x;p,\eta_3)],
  $
  whenever the corresponding denominator is positive, and set the
  quantity equal to zero otherwise. 
  For \(0<u,v\leq1\), define the Sibuya dependence function associated
  with \(\bar{\mathcal C}_\alpha\) by
  $
  \Psi_\alpha(u,v)
  =
  {\bar {\mathcal{C}}_\alpha(u,v)}/({uv});
  $
  see \cite{PintoKolev2015}.
  
  It follows from \eqref{eq:joint-copula} that
  \begin{equation}
  	\label{eq:sibuya-latent}
  	S_{12}(t,c)
  	=
  	S_1(t)S_2(c)
  	\Psi_\alpha\{S_1(t),S_2(c)\},
  	\qquad t,c\geq0.
  \end{equation}
  
  \begin{proposition}
  	\label{prop:pamo-survival-copula}
  	For \(t,c>0\), the joint survival function of \((T,C)\) admits the
  	representation
  	\begin{align}
  		S_{T,C}(t,c)
  		=
  		\min\left\{
  		S_C(c)S_T(t)^{1-\gamma^{}_T(t)},
  		S_T(t)S_C(c)^{1-\gamma^{}_C(c)}
  		\right\}
  		\Psi_\alpha\{S_1(t),S_2(c)\}.
  		\label{eq:pamo-sibuya-representation}
  	\end{align}
  	Moreover, \((T,C)\) has a unique survival copula
  	\(\bar{\mathcal C}_{T,C}\). If \(S_T\) and \(S_C\) are strictly
  	decreasing on \([0,\infty)\), its restriction to \((0,1)^2\) is
  	given by
  	\begin{align}
  		\bar{\mathcal C}_{T,C}(u,v)
  		=
  		uv
  		\min\left[
  		u^{-\gamma^{}_T\{S_T^{-1}(u)\}},
  		v^{-\gamma^{}_C\{S_C^{-1}(v)\}}
  		\right]\times
  		\Psi_\alpha\left[
  		S_1\{S_T^{-1}(u)\},
  		S_2\{S_C^{-1}(v)\}
  		\right],
  		\label{eq:pamo-survival-copula}
  	\end{align}
  \end{proposition}
  \begin{proof}
  	See Appendix \ref{P1}.
  \end{proof}

  \begin{proposition}\label{prop:observable-subdensities} 
  	For almost every \(t>0\), the subdensities
  	\(q_\delta(t)=f_{Y,\Delta}(t,\delta)\), \(\delta\in\{0,1\}\), are given by
 \begin{align}
 	q_0(t)
 	&=S_3^*(t;p,\eta_3)f_{2}(t)
 	\left[
 	1-\mathcal C_{1\mid2,\alpha}
 	\{F_{1}(t)\mid F_{2}(t)\}
 	\right],
 	\label{eq:q0-subdensity}\\
 	q_1(t)
 	&=S_3^*(t;p,\eta_3)f_{1}(t)
 	\left[
 	1-\mathcal C_{2\mid1,\alpha}
 	\{F_{2}(t)\mid F_{1}(t)\}
 	\right]
 	+pf_3(t;\eta_3)S_{12}(t,t).
 	\label{eq:q1-subdensity}
 \end{align}
 
  \end{proposition}
  
  \begin{proof}
  	See Appendix \ref{P2}.
  \end{proof}

  \begin{remark}
  	At the limiting value \(p=1\), the PCSMO model reduces to a
  	parametric-copula specialization of the fully activated
  	extended generalized Marshall--Olkin model studied by
  	\cite{helali2026extended}. The subdensity expressions in
  	Proposition~\ref{prop:observable-subdensities} then coincide
  	with those in Proposition~2 of \cite{helali2026extended}.
  \end{remark}
  
  \section{Identifiability}
  \hspace{1em}
  The PCSMO model is identifiable if any two parameter vectors
  \(\theta=(\alpha,\eta_1,\eta_2,p,\eta_3)\) and
  \(\widetilde\theta=(\widetilde\alpha,\widetilde\eta_1,
  \widetilde\eta_2,\widetilde p,\widetilde\eta_3)\) inducing the
  same distribution of \((Y,\Delta)\) necessarily satisfy
  \(\theta=\widetilde\theta\).
  
  Suppose that two such specifications induce the same
  observable distribution. Their censoring subdensities
  then agree almost everywhere, and their survival
  functions of $Y$ agree everywhere.
  Consequently, the ratio $q_0(t)/S_Y(t)$ is the same
  under both specifications almost everywhere
  wherever $S_Y(t)>0$.
  By applying  \eqref{eq:Y-survival} and \eqref{eq:q0-subdensity} from Proposition~\ref{prop:observable-subdensities},  we obtain
  \begin{equation}
  	\label{eq:observable-reduction}
  	R_0(t)
  	:=
  	\frac{q_0(t)}{S_Y(t)}
  	=
  	\frac{
  		f_{2,\eta_2}(t)
  		\left[
  		1-\mathcal C_{1\mid2,\alpha}
  		\{F_{1,\eta_1}(t)\mid F_{2,\eta_2}(t)\}
  		\right]
  	}{
  		S_{12}(t,t)
  	}.
  \end{equation}
  The common-shock survival factor cancels from
  \eqref{eq:observable-reduction}, so \(R_0\) depends only on
  \((\alpha,\eta_1,\eta_2)\). The pair \((q_0,S_Y)\) also
  determines \(q_1\), since
  \(q_1(t)=-S_Y'(t)-q_0(t)\) for almost every \(t>0\).
  Write  
  \(h_{2,\eta_2}=f_{2,\eta_2}/S_{2,\eta_2}\).
  For a continuously differentiable copula, define
\begin{equation}
	  \Omega_\alpha(u,v)
	=
	\frac{
		(1-v)\{1-\mathcal C_{1\mid2,\alpha}(u\mid v)\}
	}{
		1-u-v+\mathcal C_\alpha(u,v)
	},
	\qquad 0<u,v<1.
\end{equation}
  Then~\eqref{eq:observable-reduction} can be rewritten as
  \[
  R_0(t)
  =
  h_{2,\eta_2}(t)
  \Omega_\alpha\{F_{1,\eta_1}(t),F_{2,\eta_2}(t)\}.
  \]
  The following theorem gives sufficient conditions for
  identifiability of the PCSMO model.

  \begin{thm}
  	\label{thm:identification-conditions}
  	Suppose that  the following
  	conditions hold and \(0<p<1\) .
  	\begin{enumerate}
  		\item[(i)]For every admissible \(\eta_2\),
  		\(0<F_{2,\eta_2}(t)<1\) for every finite \(t>0\), and
  		\(h_{2,\eta_2}\) is continuous and strictly positive on
  		\((0,\infty)\). Moreover, for any admissible
  		\(\eta_2\) and \(\widetilde{\eta}_2\), the equality
  		\[
  		\lim_{t\downarrow0}
  		\frac{h_{2,\eta_2}(t)}
  		{h_{2,\widetilde{\eta}_2}(t)}
  		=1
  		\]
  		implies that \(\eta_2=\widetilde{\eta}_2\).

  		\item[(ii)]
  		For every admissible
  		\((\alpha,\eta_1,\eta_2)\), \(S_{12}(t,t)>0\) for all \(t>0\), and
  		\(\Omega_\alpha\{F_{1,\eta_1}(t),F_{2,\eta_2}(t)\}\) is continuous in \(t\)
  		on \((0,\infty)\).
  		
  		\item[(iii)]
  		For  every admissible
  		\((\alpha,\eta_1,\eta_2)\),
  		$
  		\lim_{t\downarrow0}
  		\Omega_\alpha\{F_{1,\eta_1}(t),F_{2,\eta_2}(t)\}=1.
  		$

  		\item[(iv)]
  		For any fixed admissible \(\eta_2\), any admissible
  		\((\alpha,\eta_1)\), and any
  		\((\widetilde\alpha, \widetilde\eta_1)\), the equality
  		\[
  		\Omega_\alpha\{  F_{1,\eta_1}(t) ,F_{2,\eta_2}(t)\}
  		=
  		\Omega_{\widetilde\alpha}
  		\{ F_{1,\widetilde\eta_1}(t) ,F_{2,\eta_2}(t)\},
  		\qquad t>0,
  		\]
  		implies \(\alpha=\widetilde\alpha\).
  		
  		\item[(v)]
  		For each admissible \(\alpha\) and each fixed \(v\in(0,1)\),
  		the function \(\Omega_\alpha(\,\cdot\,,v)\) is injective on
  		\((0,1)\).

  		\item[(vi)]
  		The families
  		$
  		\{F_{1,\eta_1}:\eta_1\in\Theta_1\}
  		\quad\text{and}\quad
  		\{F_3(\,\cdot\,;\eta_3):\eta_3\in\Theta_3\}
  		$
  		are identifiable in \(\eta_1\) and \(\eta_3\), respectively,
  		and consist of proper distribution functions.
  	\end{enumerate}
  	Then the distribution of \((Y,\Delta)\) uniquely determines
  	\(\theta\). Hence the {\rm PCSMO} model is identifiable.
  \end{thm}

    \begin{proof}
  	 See Appendix~\ref{th3.1}.
  \end{proof}

  \begin{thm}
  	\label{thm:copula-identifiability}
  	
  Suppose that the families
  	\(\{F_{1,\eta_1}:\eta_1\in\Theta_1\}\) and
  	\(\{F_{3,\eta_3}:\eta_3\in\Theta_3\}\)
  	are identifiable and consist of proper distributions. 	Let \(0<p<1\).

  	\begin{enumerate}
  		\item[(a)]
  		If \(X_2\) follows an exponential, Weibull, log-logistic,
  		log-normal, or gamma distribution, with parameters in the interior
  		of the corresponding parameter space, then condition~\textup{(i)}
  		of Theorem~\ref{thm:identification-conditions} holds.
  		
  		\item[(b)]
  		Under the assumptions above and the specification of \(X_2\)
  		in part~\textup{(a)}, conditions~\textup{(ii)}--\textup{(v)}
  		of Theorem~\ref{thm:identification-conditions} are satisfied 
  		for the
  		FGM copula with \(\alpha\in[-1,1]\setminus\{0\}\), the Frank copula
  		with \(\alpha\in\mathbb R\setminus\{0\}\), and the \(90^\circ\) and
  		\(270^\circ\) rotated Clayton copulas with \(\alpha>0\).

  	\end{enumerate}
  	Consequently, by Theorem~\ref{thm:identification-conditions},
  	the  {\rm PCSMO}  model is identifiable under these specifications.
  \end{thm}

  \begin{proof}
  	The details are given in Appendix~\ref{app:identifiability-proof}.
  \end{proof}

 \begin{remark}
 	Theorem~\ref{thm:identification-conditions} provides sufficient
 	conditions for identifiability. The standard Clayton copula
 	(unrotated) with \(\alpha>0\) does not generally satisfy
 	condition~\textup{(iii)}. When the two idiosyncratic margins
 	coincide, setting \(u=F_{1,\eta_1}(t)=F_{2,\eta_2}(t)\) gives
 	\(\lim_{u\to0^+}\Omega_\alpha(u,u)
 	=1-2^{-(\alpha+1)/\alpha}\ne1\).
 	This motivates our consideration of the \(90^\circ\) and
 	\(270^\circ\) rotated Clayton copulas, for which
 	Theorem~\ref{thm:copula-identifiability} verifies
 	conditions~\textup{(ii)}--\textup{(v)} under the stated
 	marginal assumptions. Failure of condition~\textup{(iii)}
 	for the standard Clayton copula does not, however, imply
 	nonidentifiability of the corresponding PCSMO model.
 \end{remark}

\section{Estimation}
\label{sec:likelihood-inference}
\hspace{1em}
This section develops maximum likelihood estimation and inference
for the parameter vector
\(\theta=(\alpha,\eta_1,\eta_2,p,\eta_3)\) of the PCSMO model.
Let \((Y_i,\Delta_i)\), \(i=1,\ldots,n\), be independent and
identically distributed observations as defined in
\eqref{eq:observed-data}. The copula family and the parametric
families of \(X_1\), \(X_2\), and \(X_3\) are prespecified.

  Write
$\mathcal C_{2\mid1,\alpha}(v\mid u)
=\partial\mathcal C_\alpha(u,v)/\partial u$.
Let \(q_\theta(y,\delta)\) denote the model density of
\((Y,\Delta)\), and write
\(\ell_\theta(y,\delta)=\log q_\theta(y,\delta)\).
By Proposition~\ref{prop:observable-subdensities}, the log-likelihood
based on \((Y_i,\Delta_i)\), \(i=1,\ldots,n\), is
  \begin{equation}\label{eq:observed-loglikelihood}
  	\begin{aligned}
  		\ell_n(\theta)
  		&=\sum_{i=1}^n\ell_\theta(Y_i,\Delta_i)\\
  		&=\sum_{i=1}^n(1-\Delta_i)
  		\log\Bigl\{
  		S_3^*(Y_i;p,\eta_3)f_{2,\eta_2}(Y_i) 
  		\bigl[1-\mathcal C_{1\mid2,\alpha}
  		\{F_{1,\eta_1}(Y_i)\mid F_{2,\eta_2}(Y_i)\}\bigr]
  		\Bigr\}\\
  		&\quad+\sum_{i=1}^n\Delta_i
  		\log\Bigl\{
  		S_3^*(Y_i;p,\eta_3)f_{1,\eta_1}(Y_i) 
  		\bigl[1-\mathcal C_{2\mid1,\alpha}
  		\{F_{2,\eta_2}(Y_i)\mid F_{1,\eta_1}(Y_i)\}\bigr]\\
  		&\qquad\qquad
  		+pf_3(Y_i;\eta_3)S_{12}(Y_i,Y_i)
  		\Bigr\}.
  	\end{aligned}
  \end{equation}
  
  Let $\Theta_K$ be a fixed compact subset of the interior
  of $\Theta$, with nonempty interior,
  and let
  \(\widehat\theta_n\) be a measurable maximum likelihood estimator
  satisfying
  \begin{equation}\label{eq:pcsmo-mle}
  	\widehat\theta_n
  	=
  	\operatorname*{arg\,max}_{\theta\in\Theta_K}
  	\ell_n(\theta).
  \end{equation}
  
  To accommodate possible copula misspecification, let
  \(g_0(y,\delta)\) denote the true density of \((Y,\Delta)\) with
  respect to \(\nu\), the product of Lebesgue measure on
  \((0,\infty)\) and counting measure on \(\{0,1\}\), and let
  \(E_0\) denote expectation under \(g_0\). Following
  \citet{white1982}, let \(\theta^\star\) be the unique minimizer
  over \(\Theta_K\) of the Kullback--Leibler divergence from
  \(g_0\) to \(q_\theta\). Equivalently, under the corresponding
  integrability conditions, \(\theta^\star\) uniquely maximizes
  \(E_0\{\ell_\theta(Y,\Delta)\}\). If \(g_0\) does not belong to
  the model family \(\{q_\theta:\theta\in\Theta_K\}\), then
  \(\theta^\star\) is the pseudo-true parameter targeted by the
  quasi-maximum likelihood estimator \(\widehat\theta_n\).
  
  The following result applies the regularity conditions of
  \citet{white1982} to \(g_0\) and the observable model family
  \(\{q_\theta:\theta\in\Theta_K\}\).

  \begin{thm}\label{thm:misspecified-mle}
Let $\widehat\theta_n$ be defined by \eqref{eq:pcsmo-mle}
and let $\theta^\star$ be the unique Kullback--Leibler minimizer
defined above. For fixed parameter dimension $d$, the following
results hold as $n\to\infty$.
  	\begin{enumerate}
  		\item[(i)]
  		Under assumptions A1--A3 of \citet{white1982},
  	$
  		\widehat\theta_n \rightarrow\theta^\star 
  	$ in probability.
  		
  		\item[(ii)]
  		Under assumptions A1--A6 of \citet{white1982},
  	$
  			\sqrt n(\widehat\theta_n-\theta^\star)
  		 \rightarrow
  			N (0,V(\theta^\star) ) 
  	$ in distribution, 
  		where $V(\theta^\star)
  		=
  		J(\theta^\star)^{-1}
  		\mathcal K(\theta^\star)
  		J(\theta^\star)^{-1}$, with 
  			\[
  		J(\theta)
  		=
  		-E_0\left
  	(	\frac{\partial^2\ell_\theta(Y,\Delta)}
  		{\partial\theta\,\partial\theta^{\mathsf T}}
  		\right),
  		\qquad
  		\mathcal K(\theta)
  		=
  		E_0\left[
  		\left 
  		(\frac{\partial\ell_\theta(Y,\Delta)}
  		{\partial\theta}	\right )
  		\left 
  		(\frac{\partial\ell_\theta(Y,\Delta)}
  		{\partial\theta}
  		\right) ^{\mathsf T}
  		\right],
  		\]
  	\end{enumerate}
  \end{thm}

\begin{proof}
	Part~\textup{(i)} follows from Theorems~2.1 and~2.2 of
	\citet{white1982}, and part~\textup{(ii)} follows from
	Theorem~3.2 therein.
\end{proof}
  
  Let \(\widehat J_n\) and \(\widehat{\mathcal K}_n\) denote the
  empirical counterparts of \(J(\theta)\) and
  \(\mathcal K(\theta)\), respectively, evaluated at
  \(\widehat\theta_n\), and define
$
  \widehat V_n
  =
  \widehat J_n^{-1}
  \widehat{\mathcal K}_n
  \widehat J_n^{-1}.
$
  Under the assumptions of
  Theorem~\ref{thm:misspecified-mle}\textup{(ii)},
  Theorem~3.2 of \citet{white1982} gives
  $\widehat V_n\xrightarrow{p}V(\theta^\star)$.
  Hence $\widehat V_n/n$ estimates the asymptotic covariance
  matrix of $\widehat\theta_n$, and a nominal
  $100(1-\xi)\%$ Wald interval for $\theta_j^\star$ is
  \begin{equation}\label{eq:pcsmo-wald}
  	\widehat\theta_{n,j}
  	\mathbin{\pm}
  	z_{1-\xi/2}\sqrt{\widehat V_{n,jj}/n},
  	\qquad j=1,\ldots,d,
  \end{equation}
  where $0<\xi<1$ and $z_{1-\xi/2}$ is the
  $(1-\xi/2)$ quantile of the standard normal distribution.
  
  Suppose that the model is correctly specified and that
  the true parameter $\theta_0$ is an interior point of $\Theta_K$.
The identifiability
conditions of Theorem~\ref{thm:identification-conditions} and
assumption A7 of \citet{white1982} imply that
\(\theta^\star=\theta_0\) and
\(V(\theta_0)=J(\theta_0)^{-1}\), so that
\(\widehat J_n^{-1}/n\) consistently estimates the asymptotic
covariance matrix of \(\widehat\theta_n\).

\section{Simulation study}
\label{sec:simulation}
\hspace{1em}
We assess the finite-sample performance of maximum likelihood
estimation and Wald inference in three scenarios. We first
consider correct specification, then examine sensitivity to
copula misspecification, and finally vary the probability of
common-shock activation.

We use exponential distributions throughout. For $t\geq 0$,
the distribution functions of the idiosyncratic times are
$F_{j,\eta_j}(t)=1-\exp(-\eta_j t)$ for $j=1,2$, and that of
the common-shock time $X_3$ conditional on activation is
$F_3(t;\eta_3)=1-\exp(-\eta_3 t)$. In Scenarios~1 and~2,
the generating rates are $(\eta_1,\eta_2,\eta_3)=(2.1,1.4,4.5)$
and the activation probability is $p=0.75$.

For each observation, we generate $(X_1,X_2)$ using the
specified copula $\mathcal C_\alpha$, with the dependence level
indexed by Kendall's $\tau$. Independently of $(X_1,X_2)$, we
draw $X_3^*$ from $F_3(\cdot;\eta_3)$ with probability $p$ and
set $X_3^*=+\infty$ otherwise. We then obtain $(T,C)$ and
$(Y,\Delta)$ from \eqref{eq:pamo-model} and
\eqref{eq:observed-data}, respectively. A common shock that
occurs before both idiosyncratic times gives $T=C$ and is
recorded as an event ($\Delta=1$).  

For each setting and each sample size $n\in\{500,1000\}$, we
generate 1,000 independent samples. For each fit, we estimate
$\theta=(\alpha,\eta_1,\eta_2,p,\eta_3)$ jointly by maximizing
\eqref{eq:observed-loglikelihood} and report the estimated
dependence as $\widehat{\tau}=\tau(\widehat{\alpha})$. We
summarize the results by empirical bias, empirical
standard deviation (SD), root mean squared error (RMSE), and
the empirical coverage rate (CR) of nominal $95\%$ Wald
intervals. The covariance estimator and coverage target are
specified in the corresponding subsections.

  \subsection{Scenario 1: Correct specification}
  \label{sec:simulation-correct}
  
  In this scenario, the data-generating and fitted models use the
  same copula family, exponential margins, and partial common-shock
  mechanism. We consider the FGM and Frank copulas together with
  the $90^\circ$ and $270^\circ$ rotated Clayton copulas. For
  brevity, the latter two are denoted by Clayton(90) and
  Clayton(270), respectively.
  
  Dependence is indexed by Kendall's $\tau$. The values considered
  for each copula family and their corresponding copula parameters
  are given in Table~\ref{tab:copula-settings}.
  
 \begin{table}[htbp]
 	\centering
 	\caption{Kendall's $\tau$ values and corresponding copula
 		parameters used in Scenario~1.}
 	\label{tab:copula-settings}
 	\small
 	\begin{tabular}{@{}lcc@{}}
 		\toprule
 		Copula & $\tau$ & $\alpha$ \\
 		\midrule
 		FGM
 		& $(-0.10,\ \phantom{-}0.05,\ \phantom{-}0.10)$
 		& $(-0.4500,\ 0.2250,\ 0.4500)$ \\
 		Frank
 		& $(-0.10,\ \phantom{-}0.10,\ \phantom{-}0.50)$
 		& $(-0.9074,\ 0.9074,\ 5.7363)$ \\
 		Clayton(90)
 		& $(-0.10,\ -0.20,\ -0.30)$
 		& $(\phantom{-}0.2222,\ 0.5000,\ 0.8571)$ \\
 		Clayton(270)
 		& $(-0.10,\ -0.20,\ -0.30)$
 		& $(\phantom{-}0.2222,\ 0.5000,\ 0.8571)$ \\
 		\bottomrule
 	\end{tabular}
 \end{table}
  
  The setting $\tau=-0.10$ provides a common benchmark across the
  four copula families. The remaining values cover weak positive
  dependence for the FGM copula, weak to stronger positive
  dependence for the Frank copula, and increasingly negative
  dependence for Clayton(90) and Clayton(270). The two rotated
  Clayton copulas satisfy the same relationship between $\tau$ and
  $\alpha$, but induce different asymmetric dependence structures.
  They are therefore treated as distinct models.
  
  Bias and coverage are evaluated relative to the generating
  values of $\eta_1$, $\eta_2$, $\eta_3$, $p$, and $\tau$.
  Standard errors are obtained from the inverse observed
  information matrix. For Kendall's $\tau$, the delta method is
  applied to $\widehat{\tau}=\tau(\widehat{\alpha})$.

   Tables~\ref{tab:scenario1-case1}--\ref{tab:scenario1-caseclayton270}
   show that SD and RMSE decrease for every parameter across all
   copula and dependence settings as $n$ increases from 500 to 1000.
   The positive bias of $\widehat{\eta}_3$ and the negative bias of
   $\widehat p$ also diminish throughout. Among the three rate
   parameters, $\eta_2$ has the smallest SD and RMSE, whereas
   $\eta_3$ remains the most variable.
   
  Wald coverage remains uneven despite the improvement in point
  estimation. Across all four copulas, coverage for $\eta_1$ and
  $p$ improves with sample size but remains below nominal.
  The intervals for $\eta_3$ are conservative under FGM,
  whereas those for $\eta_2$ and $\tau$ undercover under Frank
  with positive dependence. For both rotated Clayton copulas,
  coverage for $\eta_2$ stays close to nominal, but stronger
  negative dependence reduces the precision of $\widehat{\eta}_1$
  and $\widehat p$, with the greatest variability in
  $\widehat{\eta}_3$ occurring at the strongest negative
  dependence considered.
  
  At the common benchmark $\tau=-0.10$, FGM yields the smallest
  RMSEs for $\eta_1$ and $\tau$, while both rotated Clayton
  copulas yield smaller RMSEs for $\eta_2$ than FGM and Frank.
  Comparing the two rotations at matched values of $\tau$,
  Clayton(270) has smaller RMSEs for $\eta_1$ and $\tau$,
  whereas Clayton(90) has smaller RMSEs for $\eta_2$.
  Thus, even at the same level of rank association,
  estimation accuracy varies with the copula family and
  the parameter of interest.
   
\begin{figure}[H]
	\centering
	\includegraphics[width=17cm,height=8.9cm]
	{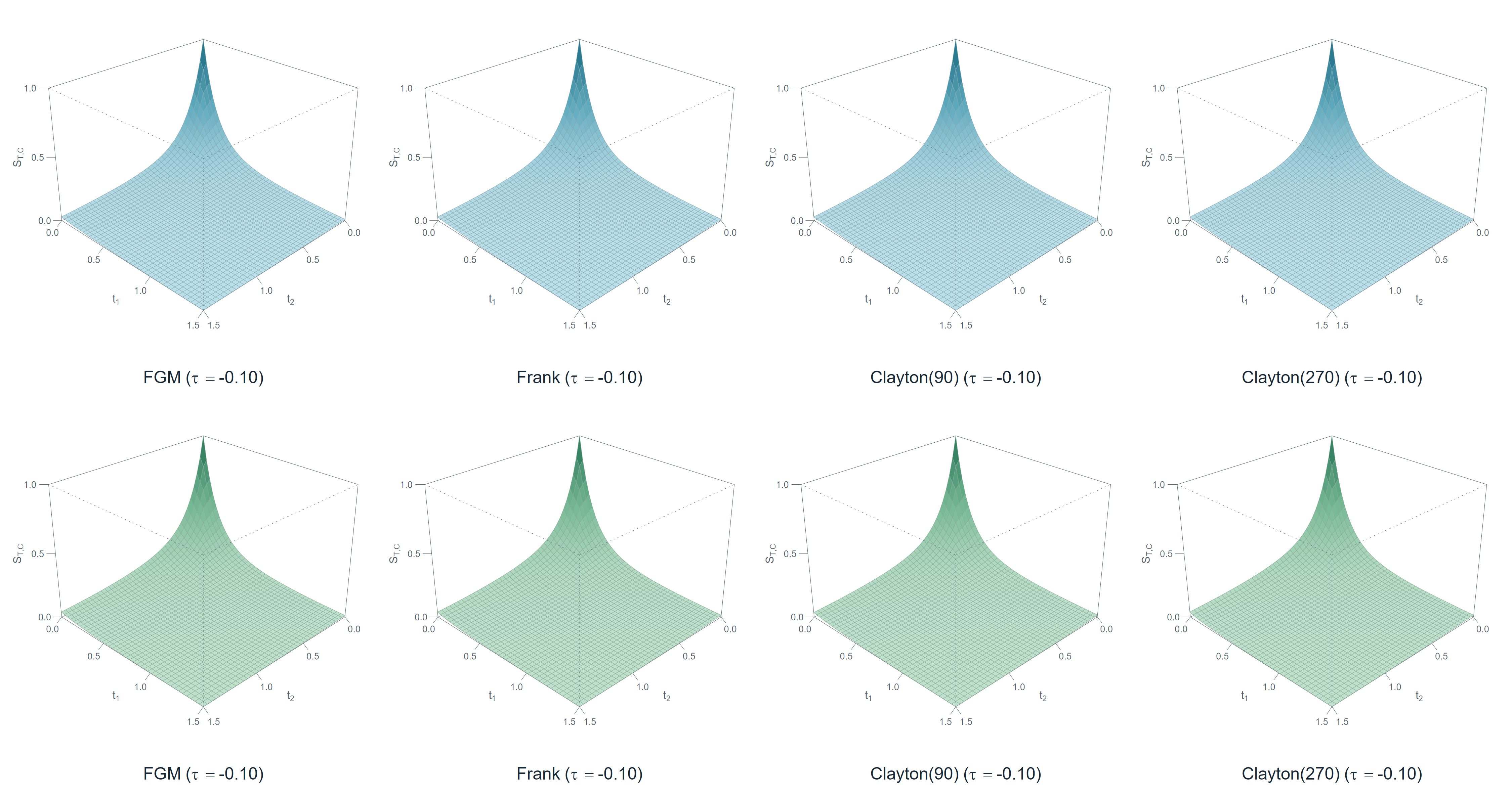}
	\vspace{-0.5cm}
	\caption{True (top row) and mean estimated (bottom row)
		joint survival surfaces $S_{T,C}(t_1,t_2)$ under four
		copula models with Kendall's $\tau=-0.10$ and sample
		size $n=500$.}
	\label{STC}
\end{figure}

  Figure~\ref{STC} compares the true and mean estimated joint
  survival surfaces at $\tau=-0.10$ and $n=500$. For all four
  copulas, the mean estimates closely match the true surfaces
  over the plotted region. Differences among the copula
  families are also modest at this dependence level.
%FGM

\begingroup
\small
\setlength{\LTcapwidth}{\textwidth}
\setlength{\tabcolsep}{2.1pt}
\renewcommand{\arraystretch}{1.08}
\begin{longtable}{@{}llc*{8}{c}@{}}
	\caption{Monte Carlo performance under the correctly specified FGM copula.}
	\label{tab:scenario1-case1}\\
	\toprule
	& & & \multicolumn{4}{c}{$n=500$}
	& \multicolumn{4}{c}{$n=1000$} \\
	\cmidrule(lr){4-7}\cmidrule(lr){8-11}
	Copula & $\tau$ & Param & Bias & SD & RMSE & CR
	& Bias & SD & RMSE & CR \\
	\midrule
	\endfirsthead
	
	\multicolumn{11}{@{}l}{\footnotesize\itshape
		Table~\ref{tab:scenario1-case1} (continued)}\\
	\toprule
	& & & \multicolumn{4}{c}{$n=500$}
	& \multicolumn{4}{c}{$n=1000$} \\
	\cmidrule(lr){4-7}\cmidrule(lr){8-11}
	Copula & $\tau$ & Param & Bias & SD & RMSE & CR
	& Bias & SD & RMSE & CR \\
	\midrule
	\endhead
	
	\midrule
	\multicolumn{11}{r}{\footnotesize\itshape
		(continued on next page)} \\
	\endfoot
	
	\bottomrule
	\endlastfoot

 % ======================= FGM copula =======================
 \multirow{15}{*}{FGM} & \multirow{5}{*}{-0.1}
 & $\eta_1$ & 0.3333 & 0.9650 & 1.0204 & 0.8780 & 0.1717 & 0.7932 & 0.8112 & 0.9120 \\
 & & $\eta_2$ & 0.0548 & 0.2281 & 0.2345 & 0.9780 & 0.0329 & 0.1658 & 0.1690 & 0.9630 \\
 & & $\eta_3$ & 1.5238 & 5.9529 & 6.1420 & 0.9880 & 0.6364 & 2.2327 & 2.3206 & 0.9870 \\
 & & $\tau$ & 0.0503 & 0.1439 & 0.1524 & 0.9900 & 0.0319 & 0.1210 & 0.1250 & 0.9790 \\
 & & $p$ & -0.1057 & 0.2244 & 0.2480 & 0.8190 & -0.0622 & 0.1839 & 0.1940 & 0.8520 \\
 \cmidrule(lr){2-11}
 
 & \multirow{5}{*}{0.05}
 & $\eta_1$ & 0.1346 & 0.8244 & 0.8349 & 0.8890 & 0.0064 & 0.6286 & 0.6283 & 0.9110 \\
 & & $\eta_2$ & -0.0014 & 0.2121 & 0.2120 & 0.9500 & 0.0066 & 0.1641 & 0.1641 & 0.9460 \\
 & & $\eta_3$ & 1.1106 & 4.1857 & 4.3285 & 0.9870 & 0.3986 & 1.6998 & 1.7451 & 0.9830 \\
 & & $\tau$ & 0.0054 & 0.1422 & 0.1422 & 0.9670 & 0.0020 & 0.1265 & 0.1265 & 0.9570 \\
 & & $p$ & -0.0703 & 0.2027 & 0.2144 & 0.8380 & -0.0273 & 0.1454 & 0.1478 & 0.8780 \\
 \cmidrule(lr){2-11}
 
 & \multirow{5}{*}{0.1}
 & $\eta_1$ & 0.0847 & 0.7727 & 0.7769 & 0.9010 & 0.0490 & 0.5604 & 0.5622 & 0.9210 \\
 & & $\eta_2$ & -0.0222 & 0.1880 & 0.1892 & 0.9630 & -0.0183 & 0.1532 & 0.1543 & 0.9500 \\
 & & $\eta_3$ & 0.8264 & 3.1153 & 3.2215 & 0.9830 & 0.3464 & 0.9277 & 0.9898 & 0.9830 \\
 & & $\tau$ & -0.0227 & 0.1393 & 0.1410 & 0.9620 & -0.0103 & 0.1162 & 0.1166 & 0.9510 \\
 & & $p$ & -0.0583 & 0.1801 & 0.1892 & 0.8600 & -0.0343 & 0.1366 & 0.1408 & 0.9060 \\
 
\end{longtable}
\endgroup

 % ====================== Frank copula ======================
 
 \begingroup
 \small
 \setlength{\LTcapwidth}{\textwidth}
 \setlength{\tabcolsep}{2.1pt}
 \renewcommand{\arraystretch}{1.08}
 \begin{longtable}{@{}llc*{8}{c}@{}}
 	\caption{Monte Carlo performance under the correctly specified Frank copula.}
 	\label{tab:scenario1-casefrank}\\
 	\toprule
 	& & & \multicolumn{4}{c}{$n=500$}
 	& \multicolumn{4}{c}{$n=1000$} \\
 	\cmidrule(lr){4-7}\cmidrule(lr){8-11}
 	Copula & $\tau$ & Param & Bias & SD & RMSE & CR
 	& Bias & SD & RMSE & CR \\
 	\midrule
 	\endfirsthead
 	
 	\multicolumn{11}{@{}l}{\footnotesize\itshape
 		Table~\ref{tab:scenario1-casefrank} (continued)}\\
 	\toprule
 	& & & \multicolumn{4}{c}{$n=500$}
 	& \multicolumn{4}{c}{$n=1000$} \\
 	\cmidrule(lr){4-7}\cmidrule(lr){8-11}
 	Copula & $\tau$ & Param & Bias & SD & RMSE & CR
 	& Bias & SD & RMSE & CR \\
 	\midrule
 	\endhead
 	
 	\midrule
 	\multicolumn{11}{r}{\footnotesize\itshape
 		(continued on next page)} \\
 	\endfoot
 	
 	\bottomrule
 	\endlastfoot

 % ======================= Frank copula =======================
 \multirow{15}{*}{Frank} & \multirow{5}{*}{-0.1}
 & $\eta_1$ & 0.0040 & 1.1213 & 1.1207 & 0.7800 & -0.0291 & 0.8610 & 0.8611 & 0.8550 \\
 & & $\eta_2$ & 0.0561 & 0.3070 & 0.3120 & 0.9380 & 0.0315 & 0.1952 & 0.1976 & 0.9480 \\
 & & $\eta_3$ & 1.4080 & 4.5912 & 4.8001 & 0.9050 & 0.6739 & 3.3730 & 3.4380 & 0.9360 \\
 & & $\tau$   & -0.0256 & 0.3114 & 0.3123 & 0.8460 & -0.0068 & 0.2254 & 0.2254 & 0.9130 \\
 & & $p$      & -0.0630 & 0.2349 & 0.2430 & 0.7310 & -0.0315 & 0.1777 & 0.1804 & 0.8020 \\
 \cmidrule(lr){2-11}
 
 & \multirow{5}{*}{0.1}
 & $\eta_1$ & 0.0828 & 0.8238 & 0.8276 & 0.8660 & 0.0135 & 0.5781 & 0.5780 & 0.9140 \\
 & & $\eta_2$ & 0.0620 & 0.3523 & 0.3576 & 0.9060 & 0.0373 & 0.2800 & 0.2824 & 0.8880 \\
 & & $\eta_3$ & 0.9693 & 4.0271 & 4.1402 & 0.9640 & 0.3523 & 1.1191 & 1.1727 & 0.9600 \\
 & & $\tau$   & 0.0267 & 0.2892 & 0.2902 & 0.8700 & 0.0156 & 0.2285 & 0.2290 & 0.8910 \\
 & & $p$      & -0.0546 & 0.1889 & 0.1966 & 0.8140 & -0.0212 & 0.1330 & 0.1346 & 0.8680 \\
 \cmidrule(lr){2-11}
 
 & \multirow{5}{*}{0.5}
 & $\eta_1$ & 0.1179 & 0.5223 & 0.5352 & 0.8930 & 0.0803 & 0.3456 & 0.3546 & 0.9360 \\
 & & $\eta_2$ & 0.0630 & 0.4226 & 0.4270 & 0.8870 & 0.0417 & 0.3096 & 0.3122 & 0.9010 \\
 & & $\eta_3$ & 0.4724 & 1.2398 & 1.3262 & 0.9720 & 0.2777 & 0.7716 & 0.8197 & 0.9690 \\
 & & $\tau$   & 0.0047 & 0.2580 & 0.2579 & 0.8010 & 0.0048 & 0.1946 & 0.1945 & 0.8470 \\
 & & $p$      & -0.0462 & 0.1374 & 0.1449 & 0.8810 & -0.0286 & 0.0968 & 0.1009 & 0.9260 \\
 
 \end{longtable}
 \endgroup

 % rotated Clayton90
 
 % ====================== Clayton(90) copula ======================
 \begingroup
 \small
 \setlength{\LTcapwidth}{\textwidth}
 \setlength{\tabcolsep}{2.1pt}
 \renewcommand{\arraystretch}{1.08}
 \begin{longtable}{@{}llc*{8}{c}@{}}
 	\caption{Monte Carlo performance under the correctly specified Clayton(90) copula.}
 	\label{tab:scenario1-caseclayton}\\
 	\toprule
 	& & & \multicolumn{4}{c}{$n=500$}
 	& \multicolumn{4}{c}{$n=1000$} \\
 	\cmidrule(lr){4-7}\cmidrule(lr){8-11}
 	Copula & $\tau$ & Param & Bias & SD & RMSE & CR
 	& Bias & SD & RMSE & CR \\
 	\midrule
 	\endfirsthead
 	
 	\multicolumn{11}{@{}l}{\footnotesize\itshape
 		Table~\ref{tab:scenario1-caseclayton} (continued)}\\
 	\toprule
 	& & & \multicolumn{4}{c}{$n=500$}
 	& \multicolumn{4}{c}{$n=1000$} \\
 	\cmidrule(lr){4-7}\cmidrule(lr){8-11}
 	Copula & $\tau$ & Param & Bias & SD & RMSE & CR
 	& Bias & SD & RMSE & CR \\
 	\midrule
 	\endhead
 	
 	\midrule
 	\multicolumn{11}{r}{\footnotesize\itshape
 		(continued on next page)} \\
 	\endfoot
 	
 	\bottomrule
 	\endlastfoot

 % ====================== Clayton(90) ======================
 \multirow{15}{*}{Clayton(90)} & \multirow{5}{*}{-0.1}
 & $\eta_1$ & -0.1295 & 1.1099 & 1.1169 & 0.8190 & -0.0943 & 0.9548 & 0.9589 & 0.8700 \\
 & & $\eta_2$ & -0.0209 & 0.1621 & 0.1634 & 0.9580 & -0.0157 & 0.1257 & 0.1266 & 0.9510 \\
 & & $\eta_3$ & 2.2056 & 9.2381 & 9.4933 & 0.9020 & 0.8541 & 3.8489 & 3.9407 & 0.8800 \\
 & & $\tau$   & -0.1307 & 0.2505 & 0.2824 & 0.8770 & -0.0898 & 0.2188 & 0.2364 & 0.9040 \\
 & & $p$      & -0.0518 & 0.2247 & 0.2305 & 0.7770 & -0.0383 & 0.1838 & 0.1877 & 0.8350 \\
 \cmidrule(lr){2-11}
 
 & \multirow{5}{*}{-0.2}
 & $\eta_1$ & 0.0097 & 1.2136 & 1.2130 & 0.8200 & -0.0330 & 1.0721 & 1.0721 & 0.8410 \\
 & & $\eta_2$ & 0.0134 & 0.1712 & 0.1716 & 0.9550 & 0.0200 & 0.1274 & 0.1289 & 0.9670 \\
 & & $\eta_3$ & 2.3023 & 9.0674 & 9.3507 & 0.9070 & 0.8723 & 2.6412 & 2.7803 & 0.8920 \\
 & & $\tau$   & -0.0860 & 0.2571 & 0.2709 & 0.8800 & -0.0566 & 0.2137 & 0.2210 & 0.9090 \\
 & & $p$      & -0.0718 & 0.2483 & 0.2584 & 0.7610 & -0.0434 & 0.2143 & 0.2185 & 0.7850 \\
 \cmidrule(lr){2-11}
 
 & \multirow{5}{*}{-0.3}
 & $\eta_1$ & 0.1170 & 1.3159 & 1.3205 & 0.7770 & 0.1268 & 1.1629 & 1.1692 & 0.7910 \\
 & & $\eta_2$ & 0.0426 & 0.1764 & 0.1814 & 0.9690 & 0.0365 & 0.1378 & 0.1425 & 0.9630 \\
 & & $\eta_3$ & 3.2148 & 11.7928 & 12.2174 & 0.9190 & 2.1683 & 8.7154 & 8.9769 & 0.9300 \\
 & & $\tau$   & -0.0610 & 0.2439 & 0.2513 & 0.8680 & -0.0306 & 0.2067 & 0.2088 & 0.8710 \\
 & & $p$      & -0.0844 & 0.2771 & 0.2895 & 0.7100 & -0.0749 & 0.2543 & 0.2650 & 0.7380 \\
 
 \end{longtable}
 \endgroup

  % rotated Clayton270
  
  % ====================== Clayton(270) copula ======================
  \begingroup
  \small
  \setlength{\LTcapwidth}{\textwidth}
  \setlength{\tabcolsep}{2.1pt}
  \renewcommand{\arraystretch}{1.08}
  \begin{longtable}{@{}llc*{8}{c}@{}}
  	\caption{Monte Carlo performance under the correctly specified Clayton(270) copula.}
  	\label{tab:scenario1-caseclayton270}\\
  	\toprule
  	& & & \multicolumn{4}{c}{$n=500$}
  	& \multicolumn{4}{c}{$n=1000$} \\
  	\cmidrule(lr){4-7}\cmidrule(lr){8-11}
  	Copula & $\tau$ & Param & Bias & SD & RMSE & CR
  	& Bias & SD & RMSE & CR \\
  	\midrule
  	\endfirsthead
  	
  	\multicolumn{11}{@{}l}{\footnotesize\itshape
  		Table~\ref{tab:scenario1-caseclayton270} (continued)}\\
  	\toprule
  	& & & \multicolumn{4}{c}{$n=500$}
  	& \multicolumn{4}{c}{$n=1000$} \\
  	\cmidrule(lr){4-7}\cmidrule(lr){8-11}
  	Copula & $\tau$ & Param & Bias & SD & RMSE & CR
  	& Bias & SD & RMSE & CR \\
  	\midrule
  	\endhead
  	
  	\midrule
  	\multicolumn{11}{r}{\footnotesize\itshape
  		(continued on next page)} \\
  	\endfoot
  	
  	\bottomrule
  	\endlastfoot
  	
  	% ====================== Clayton(270) ======================
  
  % ====================== Clayton(270) ======================
  \multirow{15}{*}{Clayton(270)} & \multirow{5}{*}{-0.1}
  & $\eta_1$ & -0.0646 & 1.0828 & 1.0842 & 0.7820 & 0.0073 & 0.8154 & 0.8150 & 0.8700 \\
  & & $\eta_2$ & -0.0169 & 0.1788 & 0.1795 & 0.9500 & -0.0019 & 0.1350 & 0.1349 & 0.9610 \\
  & & $\eta_3$ & 1.5983 & 6.3215 & 6.5173 & 0.9180 & 0.6914 & 3.1531 & 3.2265 & 0.9530 \\
  & & $\tau$   & -0.1029 & 0.2397 & 0.2607 & 0.8510 & -0.0320 & 0.1484 & 0.1517 & 0.9340 \\
  & & $p$      & -0.0607 & 0.2251 & 0.2330 & 0.7450 & -0.0427 & 0.1740 & 0.1791 & 0.8310 \\
  \cmidrule(lr){2-11}
  
  & \multirow{5}{*}{-0.2}
  & $\eta_1$ & 0.0556 & 1.1820 & 1.1827 & 0.7660 & -0.0080 & 0.9170 & 0.9166 & 0.8410 \\
  & & $\eta_2$ & 0.0235 & 0.1993 & 0.2006 & 0.9360 & 0.0230 & 0.1475 & 0.1492 & 0.9550 \\
  & & $\eta_3$ & 1.8902 & 6.4601 & 6.7278 & 0.9080 & 0.7464 & 3.7079 & 3.7804 & 0.9210 \\
  & & $\tau$   & -0.0680 & 0.2300 & 0.2397 & 0.8580 & -0.0297 & 0.1627 & 0.1653 & 0.9110 \\
  & & $p$      & -0.0939 & 0.2447 & 0.2620 & 0.7340 & -0.0483 & 0.1862 & 0.1923 & 0.8140 \\
  \cmidrule(lr){2-11}
  
  & \multirow{5}{*}{-0.3}
  & $\eta_1$ & -0.0293 & 1.2538 & 1.2535 & 0.7210 & -0.0150 & 1.0743 & 1.0739 & 0.7710 \\
  & & $\eta_2$ & 0.0488 & 0.2104 & 0.2159 & 0.9430 & 0.0253 & 0.1469 & 0.1490 & 0.9450 \\
  & & $\eta_3$ & 2.3997 & 8.8237 & 9.1399 & 0.8790 & 1.1376 & 5.1200 & 5.2424 & 0.8840 \\
  & & $\tau$   & -0.0705 & 0.2199 & 0.2308 & 0.8410 & -0.0399 & 0.1532 & 0.1583 & 0.8790 \\
  & & $p$      & -0.0811 & 0.2575 & 0.2698 & 0.7120 & -0.0595 & 0.2156 & 0.2235 & 0.7570 \\
  
  \end{longtable}
  \endgroup
  
% \vspace{-1.0cm}
\iffalse
\begin{figure}[H]
	\centering
	\includegraphics[width=16.2cm,height=11.3cm]
	{PCSMO_ST_n500_tau_m010.png}
	\vspace{-0.3cm}
		\caption{True and mean PCSMO and Kaplan--Meier estimates of
			$S_T(t)$ under four copulas.}
	\label{ST}
\end{figure}
\begin{figure}[H]
	\centering
	\includegraphics[width=16.2cm,height=10.3cm]
	{PCSMO_SC_n500_tau_m010.png}
	\vspace{-0.3cm}
	\caption{True and mean PCSMO  estimates of
		$S_C(t)$ under four copulas.
	 }
	\label{SC}
\end{figure}
\fi

\vspace{-0.8cm}

\subsection{Scenario 2: Copula misspecification}
\label{sec:simulation-misspecified}

We assess sensitivity to copula misspecification by generating
data from Frank or Clayton(90), each with Kendall's
$\tau=-0.10$. Each sample is fitted with all four copulas
considered in Scenario~1, with the generating family included
as a benchmark. The remaining data-generating settings are
unchanged from Scenario~1.

Wald intervals use the sandwich covariance estimator from
Section~\ref{sec:likelihood-inference}, with the delta method
applied to Kendall's $\tau$. Bias and coverage are evaluated
against the generating values. CR is calculated over all
1,000 replications, counting those without an available
interval as not covered. Under misspecification,
Theorem~\ref{thm:misspecified-mle}\textup{(ii)} concerns the
pseudo-true parameter, so nominal coverage of the generating
values is not guaranteed.

 Tables~\ref{tab:scenario2-case1} and~\ref{tab:scenario2-case2}
 show that the effects of copula misspecification depend on
 the generating family and the parameter of interest.
 When Frank generates the data, misspecified fits often have
 smaller RMSEs than the correct fit. At $n=1000$, FGM has
 smaller RMSEs for all parameters, while Clayton(90) has the
 smallest RMSEs for $\eta_2$, $\eta_3$, and $p$. These gains
 coexist with appreciable negative bias in $\eta_1$ and
 $\tau$ under Clayton(90).
 
 When Clayton(90) generates the data, the correct fit has
 the smallest RMSEs for $\eta_1$, $\eta_2$, $\eta_3$, and $p$
 at $n=1000$, although all three alternatives have smaller
 RMSEs for $\tau$. The misspecified fits systematically
 overestimate $\eta_1$ and underestimate $p$ at both sample
 sizes. Across the two generating models, increasing $n$
 reduces SD and RMSE throughout, but does not ensure smaller
 bias or coverage closer to nominal. Undercoverage for
 $\eta_1$ and $p$ also occurs under correct specification,
 so it cannot be attributed solely to copula misspecification.
 
\begin{figure}[H]
	\centering
	\includegraphics[width=17cm,height=8.5cm]
	{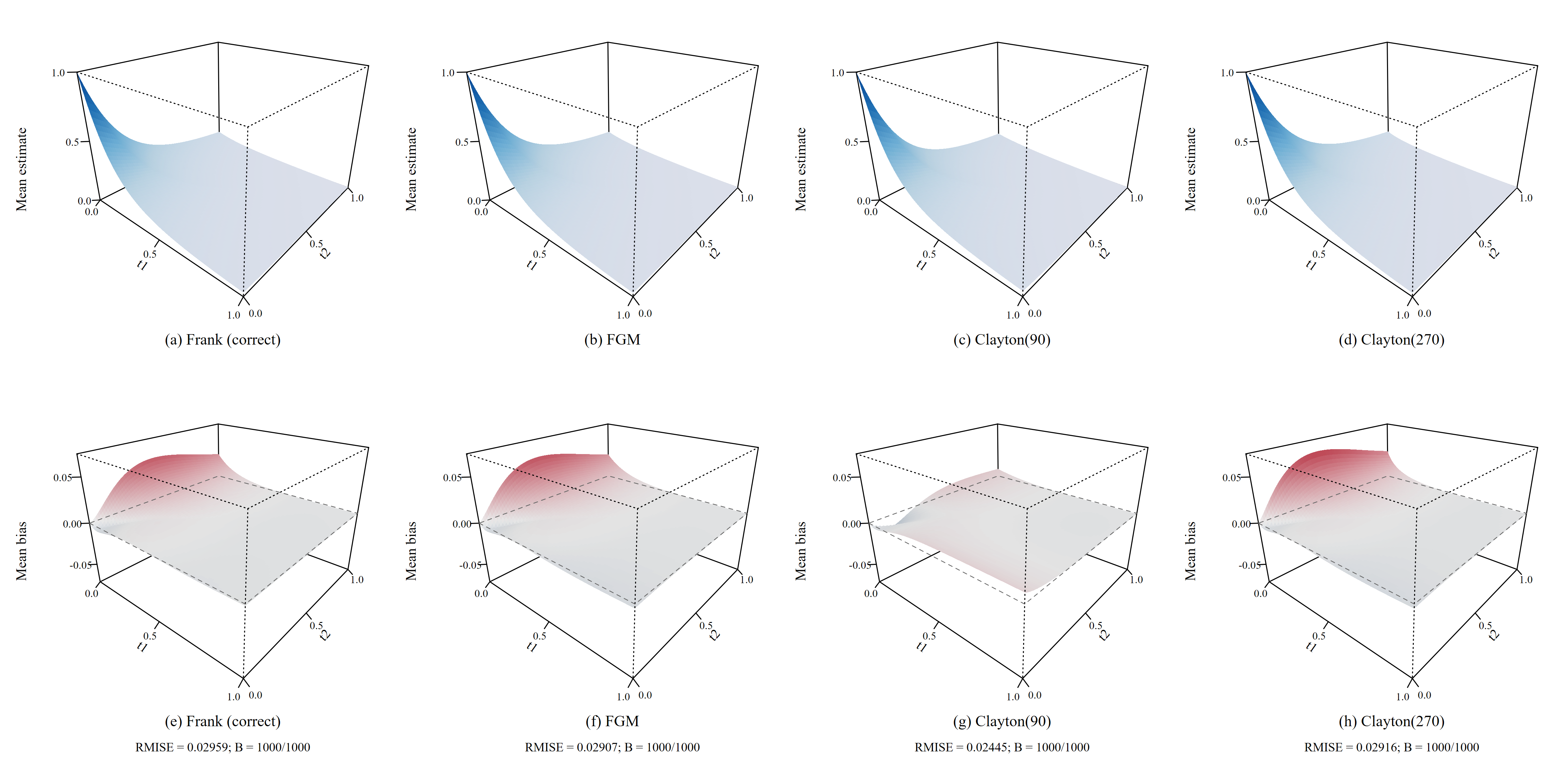}
	\vspace{-0.3cm}
\caption{Joint survival estimation when data are generated from
	the Frank copula with $\tau=-0.10$ ($n=500$). The upper row
	shows mean estimated surfaces and the lower row shows their
	bias relative to the generating surface.}
	\label{STCfrank}
\end{figure}

\begin{figure}[H]
	\centering
	\includegraphics[width=17cm,height=8.5cm]
	{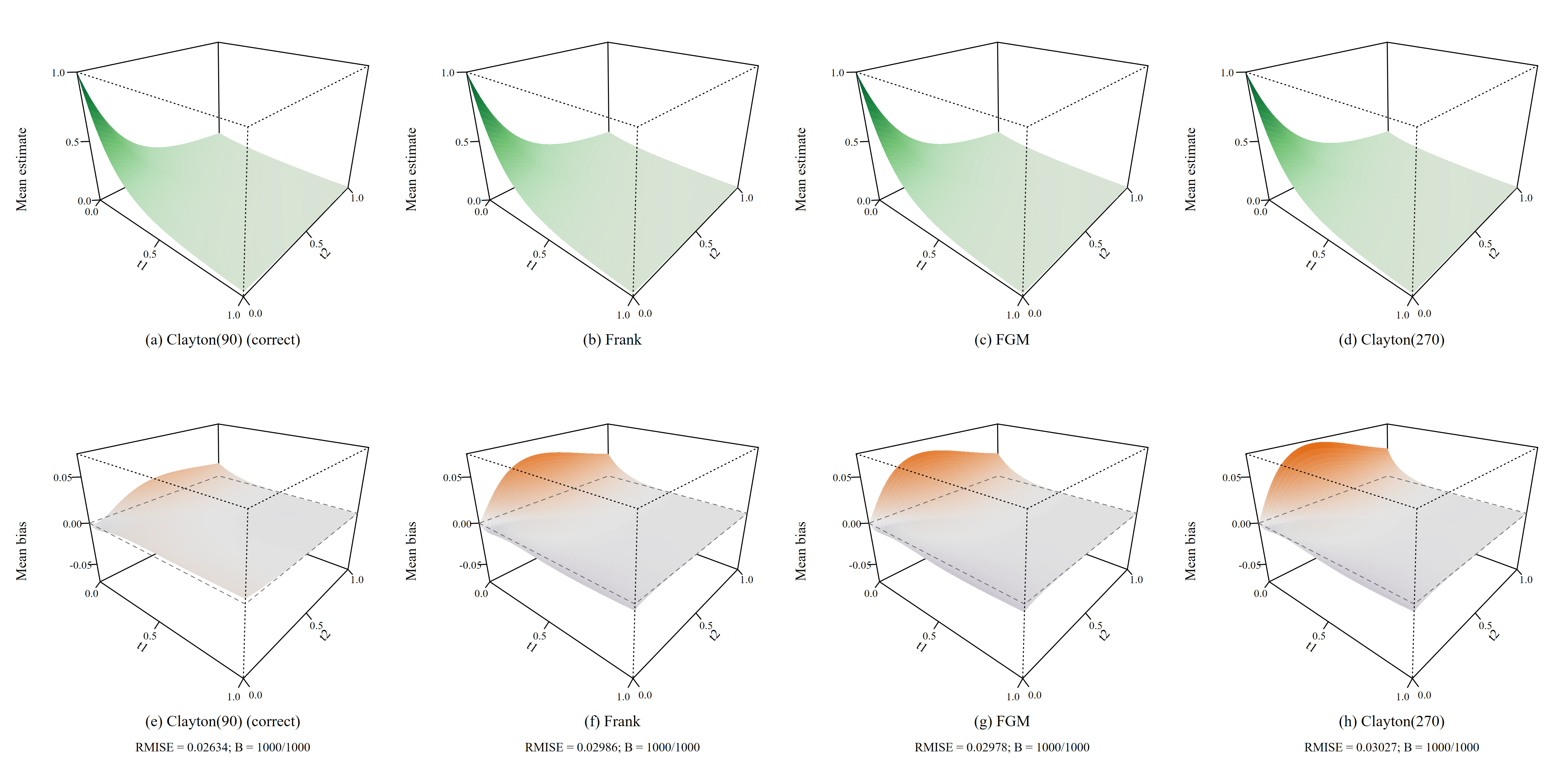}
	\vspace{-0.3cm}
\caption{Joint survival estimation when data are generated from
	the Clayton(90) copula with $\tau=-0.10$ ($n=500$). The upper
	row shows mean estimated surfaces and the lower row shows
	their bias relative to the generating surface.}
	\label{STCclayton}
\end{figure}

 Figures~\ref{STCfrank} and~\ref{STCclayton} show the mean
 estimated joint survival surfaces and their corresponding
 bias surfaces at $n=500$. We summarize overall error by
 the root mean integrated squared error (RMISE),
 \[
 \mathrm{RMISE}
 =
 \left\{
 \frac{1}{B}\sum_{b=1}^{B}
 \int_0^1\!\int_0^1
 \bigl[
 \widehat S_{T,C}^{(b)}(t_1,t_2)
 -
 S_{T,C}^{0}(t_1,t_2)
 \bigr]^2
 \,dt_2\,dt_1
 \right\}^{1/2},
 \]
 where $S_{T,C}^{0}$ is the generating survival function
 and $B=1000$. The integrals are approximated on an
 $81\times81$ grid using the two-dimensional trapezoidal
 rule. RMISE incorporates both bias and sampling variability.
 
 The mean surfaces have similar overall shapes across fitted
 copulas, but the bias surfaces reveal differences.
 For Frank-generated data, Clayton(90) has the smallest
 RMISE, while the other three fits have similar values.
 For Clayton(90)-generated data, the correct fit has the
 smallest RMISE, and the alternatives show more pronounced
 positive bias in parts of the displayed region.
 Thus, similar mean surface shapes can coexist with
 differences in joint survival error and bias in
 individual parameter estimates.
 \newpage
 %Frank
\begingroup
\small
\setlength{\LTcapwidth}{\textwidth}
\setlength{\tabcolsep}{2.1pt}
\renewcommand{\arraystretch}{1.08}
\begin{longtable}{@{}cc*{8}{c}@{}}
	\caption{Monte Carlo performance under copula misspecification when data are generated from the Frank copula with $\tau=-0.10$; the correctly specified Frank fit is included as a benchmark.}
	\label{tab:scenario2-case1}\\
	\toprule
	& & \multicolumn{4}{c}{$n=500$}
	& \multicolumn{4}{c}{$n=1000$} \\
	\cmidrule(lr){3-6}\cmidrule(lr){7-10}
	Copula & Param
	& Bias & SD & RMSE & CR
	& Bias & SD & RMSE & CR \\
	\midrule
	\endfirsthead
	
	\multicolumn{10}{@{}l}{\footnotesize\itshape
		Table~\ref{tab:scenario2-case1} (continued)}\\
	\toprule
	& & \multicolumn{4}{c}{$n=500$}
	& \multicolumn{4}{c}{$n=1000$} \\
	\cmidrule(lr){3-6}\cmidrule(lr){7-10}
	Copula & Param
	& Bias & SD & RMSE & CR
	& Bias & SD & RMSE & CR \\
	\midrule
	\endhead
	
	\midrule
	\multicolumn{10}{r}{\footnotesize\itshape
		(continued on next page)}\\
	\endfoot
	
	\bottomrule
	\endlastfoot
	
	\multirow{5}{*}{Frank (correct)}
	& $\eta_1$ & 0.3288 & 1.0288 & 1.0796 & 0.7950 & 0.1252 & 0.7982 & 0.8076 & 0.8630 \\
	& $\eta_2$ & 0.0346 & 0.2668 & 0.2689 & 0.9260 & 0.0178 & 0.1862 & 0.1870 & 0.9350 \\
	& $\eta_3$ & 1.7858 & 5.6882 & 5.9592 & 0.9600 & 0.5933 & 1.7242 & 1.8226 & 0.9390 \\
	& $\tau$   & -0.0052 & 0.2139 & 0.2138 & 0.8940 & -0.0085 & 0.1756 & 0.1757 & 0.8970 \\
	& $p$      & -0.1221 & 0.2346 & 0.2643 & 0.7700 & -0.0592 & 0.1737 & 0.1834 & 0.8450 \\
	\cmidrule(lr){1-10}
	
	\multirow{5}{*}{FGM}
	& $\eta_1$ & 0.4043 & 0.9643 & 1.0452 & 0.8370 & 0.1853 & 0.7216 & 0.7447 & 0.9090 \\
	& $\eta_2$ & 0.0358 & 0.2223 & 0.2251 & 0.9590 & 0.0177 & 0.1650 & 0.1659 & 0.9560 \\
	& $\eta_3$ & 1.7167 & 5.9734 & 6.2123 & 0.9830 & 0.5007 & 1.7266 & 1.7969 & 0.9790 \\
	& $\tau$   & 0.0349 & 0.1307 & 0.1352 & 0.9740 & 0.0225 & 0.1094 & 0.1116 & 0.9460 \\
	& $p$      & -0.1232 & 0.2312 & 0.2619 & 0.8050 & -0.0602 & 0.1698 & 0.1801 & 0.8810 \\
	\cmidrule(lr){1-10}
	
	\multirow{5}{*}{Clayton(90)}
	& $\eta_1$ & -0.2407 & 1.0095 & 1.0373 & 0.8170 & -0.4016 & 0.7988 & 0.8937 & 0.7980 \\
	& $\eta_2$ & -0.0030 & 0.1659 & 0.1658 & 0.9470 & -0.0062 & 0.1227 & 0.1228 & 0.9380 \\
	& $\eta_3$ & 1.4572 & 4.0283 & 4.2819 & 0.9030 & 0.6472 & 0.9380 & 1.1392 & 0.8340 \\
	& $\tau$   & -0.1305 & 0.2209 & 0.2565 & 0.8280 & -0.1294 & 0.2056 & 0.2428 & 0.8250 \\
	& $p$      & -0.0434 & 0.2044 & 0.2088 & 0.7990 & 0.0055 & 0.1429 & 0.1429 & 0.8420 \\
	\cmidrule(lr){1-10}
	
	\multirow{5}{*}{Clayton(270)}
	& $\eta_1$ & 0.3983 & 1.0010 & 1.0769 & 0.8050 & 0.2144 & 0.7414 & 0.7714 & 0.8950 \\
	& $\eta_2$ & -0.0158 & 0.1878 & 0.1884 & 0.9540 & -0.0125 & 0.1419 & 0.1424 & 0.9600 \\
	& $\eta_3$ & 1.7924 & 6.1497 & 6.4026 & 0.9790 & 0.4364 & 1.8185 & 1.8692 & 0.9690 \\
	& $\tau$   & -0.0245 & 0.1403 & 0.1423 & 0.9430 & -0.0115 & 0.1111 & 0.1116 & 0.9590 \\
	& $p$      & -0.1250 & 0.2377 & 0.2685 & 0.7670 & -0.0593 & 0.1731 & 0.1829 & 0.8630 \\
	
\end{longtable}
\endgroup
  
 \newpage
% Clayton(90) as the data-generating copula
    \begingroup
    \small
    \setlength{\LTcapwidth}{\textwidth}
    \setlength{\tabcolsep}{2.1pt}
    \renewcommand{\arraystretch}{1.08}
    \begin{longtable}{@{}cc*{8}{c}@{}}
    	\caption{Monte Carlo performance under copula misspecification when data are generated from the $90^\circ$ rotated Clayton copula with $\tau=-0.10$; the correctly specified fit is included as a benchmark.}
    	\label{tab:scenario2-case2}\\
    	\toprule
    	& & \multicolumn{4}{c}{$n=500$}
    	& \multicolumn{4}{c}{$n=1000$} \\
    	\cmidrule(lr){3-6}\cmidrule(lr){7-10}
    	Copula & Param
    	& Bias & SD & RMSE & CR
    	& Bias & SD & RMSE & CR \\
    	\midrule
    	\endfirsthead
    	
    	\multicolumn{10}{@{}l}{\footnotesize\itshape
    		Table~\ref{tab:scenario2-case2} (continued)}\\
    	\toprule
    	& & \multicolumn{4}{c}{$n=500$}
    	& \multicolumn{4}{c}{$n=1000$} \\
    	\cmidrule(lr){3-6}\cmidrule(lr){7-10}
    	Copula & Param
    	& Bias & SD & RMSE & CR
    	& Bias & SD & RMSE & CR \\
    	\midrule
    	\endhead
    	
    	\midrule
    	\multicolumn{10}{r}{\footnotesize\itshape
    		(continued on next page)}\\
    	\endfoot
    	
    	\bottomrule
    	\endlastfoot
    	
    	\multirow{5}{*}{Clayton(90) (correct)}
    	& $\eta_1$ & -0.0006 & 1.0507 & 1.0502 & 0.8350 & -0.0211 & 0.8531 & 0.8529 & 0.8960 \\
    	& $\eta_2$ & -0.0220 & 0.1621 & 0.1635 & 0.9350 & -0.0205 & 0.1239 & 0.1255 & 0.9320 \\
    	& $\eta_3$ & 1.7730 & 5.9317 & 6.1882 & 0.9290 & 0.6522 & 1.6584 & 1.7813 & 0.9230 \\
    	& $\tau$   & -0.0900 & 0.2122 & 0.2305 & 0.8740 & -0.0634 & 0.1771 & 0.1881 & 0.9150 \\
    	& $p$      & -0.0710 & 0.2214 & 0.2324 & 0.7930 & -0.0464 & 0.1683 & 0.1745 & 0.8550 \\
    	\cmidrule(lr){1-10}
    	
    	\multirow{5}{*}{Frank}
    	& $\eta_1$ & 0.4984 & 1.0108 & 1.1266 & 0.7710 & 0.4374 & 0.8257 & 0.9340 & 0.8060 \\
    	& $\eta_2$ & 0.0489 & 0.2915 & 0.2954 & 0.9210 & 0.0232 & 0.1865 & 0.1879 & 0.9330 \\
    	& $\eta_3$ & 1.7207 & 5.9052 & 6.1479 & 0.9580 & 0.6179 & 2.1889 & 2.2734 & 0.9590 \\
    	& $\tau$   & 0.0425 & 0.2074 & 0.2116 & 0.9050 & 0.0398 & 0.1587 & 0.1636 & 0.9280 \\
    	& $p$      & -0.1284 & 0.2392 & 0.2713 & 0.7300 & -0.1005 & 0.1954 & 0.2197 & 0.8120 \\
    	\cmidrule(lr){1-10}
    	
    	\multirow{5}{*}{FGM}
    	& $\eta_1$ & 0.5433 & 0.9575 & 1.1005 & 0.8070 & 0.4631 & 0.7769 & 0.9041 & 0.8330 \\
    	& $\eta_2$ & 0.0346 & 0.2259 & 0.2284 & 0.9490 & 0.0194 & 0.1699 & 0.1709 & 0.9410 \\
    	& $\eta_3$ & 1.7216 & 6.5529 & 6.7720 & 0.9770 & 0.5523 & 2.2187 & 2.2853 & 0.9780 \\
    	& $\tau$   & 0.0630 & 0.1369 & 0.1506 & 0.9660 & 0.0552 & 0.1102 & 0.1232 & 0.9440 \\
    	& $p$      & -0.1279 & 0.2377 & 0.2698 & 0.7790 & -0.0987 & 0.1923 & 0.2161 & 0.8420 \\
    	\cmidrule(lr){1-10}
    	
    	\multirow{5}{*}{Clayton(270)}
    	& $\eta_1$ & 0.5394 & 1.0005 & 1.1362 & 0.7620 & 0.4933 & 0.7940 & 0.9344 & 0.8180 \\
    	& $\eta_2$ & -0.0281 & 0.1800 & 0.1821 & 0.9380 & -0.0199 & 0.1378 & 0.1392 & 0.9460 \\
    	& $\eta_3$ & 2.0769 & 7.7712 & 8.0401 & 0.9720 & 0.5503 & 2.3805 & 2.4421 & 0.9790 \\
    	& $\tau$   & -0.0082 & 0.1487 & 0.1489 & 0.9420 & 0.0152 & 0.1019 & 0.1029 & 0.9690 \\
    	& $p$      & -0.1378 & 0.2439 & 0.2801 & 0.7280 & -0.1048 & 0.1946 & 0.2210 & 0.8370 \\
    	
    \end{longtable}
    \endgroup


\subsection{Scenario 3: Common-shock activation}
\label{sec:simulation-activation}

We examine the effect of common-shock activation by varying
$p_0\in\{0.3,0.6,0.9\}$ under correctly specified Frank and
Clayton(90) copulas, with
$(\eta_{1,0},\eta_{2,0},\eta_{3,0})=(2.1,1.4,4.5)$
and $\tau_0=-0.10$. Estimation and Wald interval construction
follow Scenario~1. The corresponding results for $p_0=0.75$
in Tables~\ref{tab:scenario1-casefrank}
and~\ref{tab:scenario1-caseclayton} provide a baseline for
comparison. Higher activation also reduces the censoring
probability, since terminations caused by the common shock
are recorded as events.

Tables~\ref{tab:scenario3-frank}
and~\ref{tab:scenario3-clayton}, together with the baseline
results, show that estimation of the common-shock parameters
is more accurate at intermediate activation levels.
At $n=1000$, the RMSE of $\widehat{\eta}_3$ is smallest
at $p_0=0.6$, whereas that of $\widehat p$ is smallest
at $p_0=0.75$, under both copulas. The bias of $\widehat p$
changes from positive at $p_0=0.3$ to nearly zero at
$p_0=0.6$ and negative at the higher activation levels.
Thus, increasing activation does not uniformly improve
estimation of the common-shock parameters.
For both copulas at $n=1000$, the RMSEs of $\widehat{\eta}_1$
and $\widehat{\tau}$ are smallest at $p_0=0.3$ and largest
at $p_0=0.9$. Increasing the sample size reduces SD and
RMSE across all settings, but Wald coverage for $p$
remains below the nominal level.

	 % Frank
	 \begingroup
	 \small
	 \setlength{\LTcapwidth}{\textwidth}
	 \setlength{\tabcolsep}{2.1pt}
	 \renewcommand{\arraystretch}{1.08}
	 \begin{longtable}{@{}llc*{8}{c}@{}}
	 	\caption{Monte Carlo performance under different common-shock activation probabilities for the Frank copula.}
	 	\label{tab:scenario3-frank}\\
	 	\toprule
	 	& & & \multicolumn{4}{c}{$n=500$} & \multicolumn{4}{c}{$n=1000$} \\
	 	\cmidrule(lr){4-7}\cmidrule(lr){8-11}
	 	Copula & $p$ & Param & Bias & SD & RMSE & CR & Bias & SD & RMSE & CR \\
	 	\midrule
	 	\endfirsthead
	 	
	 	\multicolumn{11}{@{}l}{\footnotesize\itshape Table~\ref{tab:scenario3-frank} (continued)}\\
	 	\toprule
	 	& & & \multicolumn{4}{c}{$n=500$} & \multicolumn{4}{c}{$n=1000$} \\
	 	\cmidrule(lr){4-7}\cmidrule(lr){8-11}
	 	Copula & $p$ & Param & Bias & SD & RMSE & CR & Bias & SD & RMSE & CR \\
	 	\midrule
	 	\endhead
	 	
	 	\midrule
	 	\multicolumn{11}{r}{\footnotesize\itshape (continued on next page)} \\
	 	\endfoot
	 	
	 	\bottomrule
	 	\endlastfoot
	 	
	 	\multirow{15}{*}{Frank} & \multirow{5}{*}{0.3}
	 	& $\eta_1$ & -0.3074 & 0.7466 & 0.8070 & 0.8470 & -0.1895 & 0.5955 & 0.6247 & 0.8870 \\
	 	& & $\eta_2$ & 0.0751 & 0.3076 & 0.3165 & 0.9310 & 0.0357 & 0.1743 & 0.1778 & 0.9330 \\
	 	& & $\eta_3$ & 2.6649 & 10.1963 & 10.5338 & 0.8160 & 1.6169 & 6.4365 & 6.6333 & 0.8130 \\
	 	& & $\tau$   & 0.0080 & 0.2941 & 0.2941 & 0.8510 & 0.0049 & 0.1941 & 0.1940 & 0.9300 \\
	 	& & $p$      & 0.1387 & 0.2815 & 0.3137 & 0.7200 & 0.0924 & 0.2470 & 0.2636 & 0.7420 \\
	 	\cmidrule(lr){2-11}
	 	
	 	& \multirow{5}{*}{0.6}
	 	& $\eta_1$ & -0.1424 & 0.8781 & 0.8891 & 0.8280 & -0.0860 & 0.6890 & 0.6940 & 0.8800 \\
	 	& & $\eta_2$ & 0.0558 & 0.2880 & 0.2932 & 0.9270 & 0.0458 & 0.2146 & 0.2194 & 0.9430 \\
	 	& & $\eta_3$ & 1.4986 & 5.4040 & 5.6053 & 0.9740 & 0.5407 & 1.6079 & 1.6956 & 0.9550 \\
	 	& & $\tau$   & -0.0073 & 0.2875 & 0.2875 & 0.8680 & 0.0054 & 0.2155 & 0.2155 & 0.9160 \\
	 	& & $p$      & 0.0092 & 0.2303 & 0.2303 & 0.7330 & 0.0066 & 0.1864 & 0.1864 & 0.8160 \\
	 	\cmidrule(lr){2-11}
	 	
	 	& \multirow{5}{*}{0.9}
	 	& $\eta_1$ & 0.4479 & 1.6460 & 1.7051 & 0.7070 & 0.3550 & 1.4483 & 1.4905 & 0.7480 \\
	 	& & $\eta_2$ & 0.0575 & 0.3637 & 0.3680 & 0.9400 & 0.0212 & 0.2072 & 0.2082 & 0.9520 \\
	 	& & $\eta_3$ & 2.6961 & 10.3105 & 10.6522 & 0.8380 & 1.0865 & 4.1533 & 4.2910 & 0.8570 \\
	 	& & $\tau$   & -0.0457 & 0.3505 & 0.3532 & 0.8070 & -0.0204 & 0.2833 & 0.2839 & 0.8630 \\
	 	& & $p$      & -0.1623 & 0.2800 & 0.3235 & 0.7110 & -0.1287 & 0.2460 & 0.2775 & 0.7540 \\
	 	
	 \end{longtable}
	 \endgroup
 
 % rotated Clayton90
 \begingroup
 \small
 \setlength{\LTcapwidth}{\textwidth}
 \setlength{\tabcolsep}{2.1pt}
 \renewcommand{\arraystretch}{1.08}
 \begin{longtable}{@{}llc*{8}{c}@{}}
 	\caption{Monte Carlo performance under different common-shock activation probabilities for the Clayton(90) copula.}
 	\label{tab:scenario3-clayton}\\
 	\toprule
 	& & & \multicolumn{4}{c}{$n=500$} & \multicolumn{4}{c}{$n=1000$} \\
 	\cmidrule(lr){4-7}\cmidrule(lr){8-11}
 	Copula & $p$ & Param & Bias & SD & RMSE & CR & Bias & SD & RMSE & CR \\
 	\midrule
 	\endfirsthead
 	
 	\multicolumn{11}{@{}l}{\footnotesize\itshape Table~\ref{tab:scenario3-clayton} (continued)}\\
 	\toprule
 	& & & \multicolumn{4}{c}{$n=500$} & \multicolumn{4}{c}{$n=1000$} \\
 	\cmidrule(lr){4-7}\cmidrule(lr){8-11}
 	Copula & $p$ & Param & Bias & SD & RMSE & CR & Bias & SD & RMSE & CR \\
 	\midrule
 	\endhead
 	
 	\midrule
 	\multicolumn{11}{r}{\footnotesize\itshape (continued on next page)} \\
 	\endfoot
 	
 	\bottomrule
 	\endlastfoot
 	
 	% ====================== Clayton(90) ======================
 	\multirow{15}{*}{Clayton(90)} & \multirow{5}{*}{0.3}
 	& $\eta_1$ & -0.4422 & 0.7607 & 0.8795 & 0.8150 & -0.2645 & 0.6362 & 0.6887 & 0.8670 \\
 	& & $\eta_2$ & -0.0261 & 0.1515 & 0.1537 & 0.9380 & -0.0150 & 0.1154 & 0.1163 & 0.9280 \\
 	& & $\eta_3$ & 3.0844 & 12.0377 & 12.4207 & 0.8600 & 2.1778 & 9.7368 & 9.9726 & 0.8990 \\
 	& & $\tau$   & -0.1297 & 0.2350 & 0.2683 & 0.8690 & -0.0711 & 0.1781 & 0.1917 & 0.9150 \\
 	& & $p$      & 0.1505 & 0.2692 & 0.3083 & 0.7460 & 0.1001 & 0.2257 & 0.2468 & 0.8380 \\
 	\cmidrule(lr){2-11}
 	
 	& \multirow{5}{*}{0.6}
 	& $\eta_1$ & -0.2337 & 0.9001 & 0.9295 & 0.8470 & -0.1328 & 0.7848 & 0.7955 & 0.8900 \\
 	& & $\eta_2$ & -0.0277 & 0.1540 & 0.1563 & 0.9450 & -0.0122 & 0.1220 & 0.1226 & 0.9380 \\
 	& & $\eta_3$ & 1.6301 & 7.0925 & 7.2739 & 0.9860 & 0.8289 & 2.2588 & 2.4050 & 0.9820 \\
 	& & $\tau$   & -0.1182 & 0.2339 & 0.2619 & 0.8880 & -0.0682 & 0.1908 & 0.2026 & 0.9170 \\
 	& & $p$      & 0.0054 & 0.2210 & 0.2210 & 0.8060 & -0.0027 & 0.1942 & 0.1941 & 0.8250 \\
 	\cmidrule(lr){2-11}
 	
 	& \multirow{5}{*}{0.9}
 	& $\eta_1$ & 0.3452 & 1.5655 & 1.6024 & 0.7900 & 0.1873 & 1.3912 & 1.4031 & 0.8030 \\
 	& & $\eta_2$ & -0.0349 & 0.1724 & 0.1758 & 0.9620 & -0.0279 & 0.1270 & 0.1300 & 0.9540 \\
 	& & $\eta_3$ & 2.6031 & 9.9321 & 10.2628 & 0.8500 & 1.4936 & 6.9247 & 7.0806 & 0.8510 \\
 	& & $\tau$   & -0.1341 & 0.2646 & 0.2965 & 0.8760 & -0.1138 & 0.2346 & 0.2607 & 0.9090 \\
 	& & $p$      & -0.1666 & 0.2744 & 0.3208 & 0.7920 & -0.1177 & 0.2319 & 0.2599 & 0.7970 \\
 	
 \end{longtable}
 \endgroup

  \section{Real data example}
   \hspace{1em}
   
   We illustrate the PCSMO model using the liver-transplant
   waiting-list data described by \citet{collett2023} and
   available as the \texttt{liver} data set in the R package
   \texttt{depCensoring}. The sample comprises 281 patients
   with end-stage liver disease, including 64 deaths and
   217 censored observations, giving a censoring proportion
   of 77.2\%. The variable \texttt{time} records the observed
   waiting-list time in days, and \texttt{status} indicates
   death (1) or censoring (0). Following
   \citet{tian2024statistical} and \citet{samanta2021bayesian},
   we convert the observed times from days to years by setting
   \(Y_i=\texttt{time}_i/365\) and take
   \(\Delta_i=\texttt{status}_i\). Thus, \(T_i\) is the latent
   time to waiting-list death and \(C_i\) is the composite
   censoring time, which includes transplantation and other
   reasons for censoring that are not distinguished in the data.

  Within the PCSMO representation, \(X_{1i}\) and \(X_{2i}\)
  describe the idiosyncratic event and censoring times, while
  \(X_{3i}^{*}\) represents a latent, partially activated common
  termination mechanism. A common shock preceding both
  idiosyncratic times gives \(T_i=C_i=X_{3i}^{*}\) and is assigned
  to \(\Delta_i=1\), as specified by the model. This mechanism
  provides a statistical representation of dependence; individual
  common-shock events are not identified in the data. We use
  exponential distributions for the three shock times and jointly
  estimate all parameters under the FGM, Frank, Clayton(90), and
  Clayton(270) copulas.

\begin{table}[htbp]
	\centering
	\caption{Maximum likelihood estimates under four PCSMO
		copula specifications.}
	\label{tab:liver-estimates}
	\begin{tabular}{l
			S[table-format=1.4]
			S[table-format=1.4]
			S[table-format=1.4]
			S[table-format=1.4]
			S[table-format=-1.4]
			S[table-format=-1.5]
			S[table-format=-3.4]}
		\hline
		Copula & {$\eta_1$} & {$\eta_2$} & {$\eta_3$}
		& {$p$} & {$\alpha$} & {$\tau$}
		& {$\log\text{likelihood}$} \\
		\hline
		FGM
		& 0.1508 & 1.3759 & 3.6576 & 0.1592
		& -0.9998 & -0.2222  & -258.1569 \\
		Frank
		& 0.5048 & 1.5156 & 2.6079 & 0.1014
		&  3.0984 &  0.3158  & -258.1365 \\
		Clayton(90)
		& 0.0766 & 1.3551 & 3.0361 & 0.2158
		&  3.2535 & -0.6193  & -258.0881 \\
		Clayton(270)
		& 0.2691 & 1.4139 & 3.9932 & 0.1154
		&  0.0001 & -0.00005 & -258.4346 \\
		\hline
	\end{tabular}
\end{table}
 
Table~\ref{tab:liver-estimates} shows that the four copula
specifications yield similar maximized log-likelihoods, providing
little empirical basis for preferring one model on likelihood alone.
Although the estimate of \(\eta_2\) is relatively stable, the estimates
of \(\eta_1\), \(p\), and \(\tau\) are more sensitive to the assumed
copula. Here, \(\tau\) describes dependence between \(X_1\) and \(X_2\),
whereas dependence between \(T\) and \(C\) also arises from the common
shock. Because the likelihood is determined by the observed
subdensities rather than the full latent bivariate distribution, joint
adjustment of the marginal, copula, and common-shock parameters can
produce comparable fits under different dependence structures. 

\section{ Discussion and future research}
\hspace{1em}
   This work extends the Marshall--Olkin framework for dependent
   censoring by allowing partial activation of the common-shock
   mechanism. 
Under the stated model assumptions, the common-shock activation
probability and the copula association parameter are jointly
identifiable from the distribution of the censored observations.
   This provides a framework for survival inference
   that accommodates both sources of dependence and allows their
   respective contributions to be examined within the assumed model.

A further extension is to incorporate covariates into the
shock-time distributions, the copula association parameter,
and the activation probability. This would allow observed
heterogeneity to affect both the timing of termination and
the sources of dependence. Semiparametric specifications
for selected shock-time distributions could also reduce
reliance on fixed marginal families. Both extensions require
new identification and inference results, especially when
covariates enter several model components or greater
marginal flexibility makes the dependence mechanisms
harder to distinguish.

\section*{Appendix} 
\begin{appendix}
	\section{Proof of Proposition \ref{prop:pamo-survival-copula}}\label{P1}
	\begin{proof}
		From \eqref{eq:pamo-marginals} and the definitions of
		\(\gamma_T\) and \(\gamma_C\), with the convention adopted above,
		\[
		S_T(t)^{1-\gamma_T(t)}=S_1(t),
		\qquad
		S_C(c)^{1-\gamma_C(c)}=S_2(c).
		\]
		
		Using \eqref{eq:joint-survival} and \eqref{eq:sibuya-latent}, we obtain
		\begin{align*}
			S_{T,C}(t,c)
			&=
			S_1(t)S_2(c)
			S_3^*\{\max(t,c);p,\eta_3\}
			\Psi_\alpha\{S_1(t),S_2(c)\}\\
			&=
			S_1(t)S_2(c)
			\min\left\{
			S_3^*(t;p,\eta_3),
			S_3^*(c;p,\eta_3)
			\right\}
			\Psi_\alpha\{S_1(t),S_2(c)\}\\
			&=
			\min\left\{
			S_1(t)S_2(c)S_3^*(c;p,\eta_3),
			S_1(t)S_2(c)S_3^*(t;p,\eta_3)
			\right\}
			\Psi_\alpha\{S_1(t),S_2(c)\}\\
			&=
			\min\left\{
			S_C(c)S_1(t),
			S_T(t)S_2(c)
			\right\}
			\Psi_\alpha\{S_1(t),S_2(c)\}\\
			&=
			\min\left\{
			S_C(c)S_T(t)^{1-\gamma_T(t)},
			S_T(t)S_C(c)^{1-\gamma_C(c)}
			\right\}
			\Psi_\alpha\{S_1(t),S_2(c)\}.
		\end{align*}
		Here the second equality follows from the monotonicity of
		\(S_3^*(\,\cdot\,;p,\eta_3)\). This proves
		\eqref{eq:pamo-sibuya-representation}.
		
		Since \(S_T\) and \(S_C\) are continuous, Sklar's theorem yields a
		unique survival copula \(\bar{\mathcal C}_{T,C}\). If both survival
		functions are strictly decreasing on \([0,\infty)\), then for
		\(u,v\in(0,1)\),
		\[
		t=S_T^{-1}(u),
		\qquad
		c=S_C^{-1}(v).
		\]
		Substituting these expressions into
		\eqref{eq:pamo-sibuya-representation} gives
		\[
		\bar{\mathcal C}_{T,C}(u,v)
		=
		uv
		\min\left[
		u^{-\gamma_T\{S_T^{-1}(u)\}},
		v^{-\gamma_C\{S_C^{-1}(v)\}}
		\right]
		\Psi_\alpha
		\left[
		S_1\{S_T^{-1}(u)\},
		S_2\{S_C^{-1}(v)\}
		\right],
		\]
		which is \eqref{eq:pamo-survival-copula}.
	\end{proof}
	
	\section{Proof of Proposition \ref{prop:observable-subdensities}}\label{P2}
	\begin{proof}
		Differentiating \eqref{eq:Y-survival} and using the partial-derivative
		representations of \(S_{12}\) gives, for almost every \(y>0\),
	\begin{align}
		f_Y(y)
		&=S_3^*(y;p,\eta_3)
		\Bigl[
		f_{2 }(y)
		\bigl\{1-\mathcal C_{1\mid2,\alpha}
		(F_{1 }(y)\mid F_{2 }(y))\bigr\} \nonumber\\
		&\qquad\qquad\quad
		+f_{1 }(y)
		\bigl\{1-\mathcal C_{2\mid1,\alpha}
		(F_{2 }(y)\mid F_{1 }(y))\bigr\}
		\Bigr]
		+pf_3(y;\eta_3)S_{12}(y,y).
		\label{eq:Y-density}
	\end{align}
		
		By \textit{Theorem~1}  of \cite{arnold1983identifiability},
		\[
		q_0(t)
		=
		-\lim_{c\uparrow t}
		\frac{\partial}{\partial c}
		P(T>t,C>c).
		\]
		For \(c<t\), \eqref{eq:joint-survival} gives
		\[
		P(T>t,C>c)
		=
		S_{12}(t,c)S_3^*(t;p,\eta_3),
		\]
		since \(\max(t,c)=t\). Therefore,
	\begin{align*}
		q_0(t)
		&=-S_3^*(t;p,\eta_3)
		\lim_{c\uparrow t}
		\frac{\partial}{\partial c}S_{12}(t,c)\\
		&=S_3^*(t;p,\eta_3)f_{2 }(t)
		\left[
		1-\mathcal C_{1\mid2,\alpha}
		\{F_{1 }(t)\mid F_{2 }(t)\}
		\right].
	\end{align*}
		which proves \eqref{eq:q0-subdensity}.
		
		Since
		$
		f_Y(t)=q_0(t)+q_1(t)
		$
		for almost every \(t>0\), substitution of
		\eqref{eq:Y-density} and \eqref{eq:q0-subdensity} gives
		\eqref{eq:q1-subdensity}.  
	\end{proof}
		\section{Proof of Theorem~\ref{thm:identification-conditions}}\label{th3.1}
		 \begin{proof}
			Suppose that \(\theta\) and \(\widetilde\theta\) induce the same
			distribution of \((Y,\Delta)\). Their censoring subdensities agree
			almost everywhere, and their observable survival functions agree
			everywhere. 
			Conditions~\textup{(i)} and~\textup{(ii)} make both versions of
			\(R_0=q_0/S_Y\) continuous on \((0,\infty)\), so they agree
			for every \(t>0\). Consequently,
			\begin{equation}\label{R0-wide}
				h_{2,\eta_2}(t)
				\Omega_\alpha
				\{F_{1,\eta_1}(t),F_{2,\eta_2}(t)\} =
				h_{2,\widetilde\eta_2}(t)
				\Omega_{\widetilde\alpha}
				\{F_{1,\widetilde\eta_1}(t),
				F_{2,\widetilde\eta_2}(t)\}.
			\end{equation}
			
			By condition~\textup{(iii)}, both \(\Omega\)-terms converge to one
			as \(t\downarrow0\). Hence
			
			\begin{equation*} 
				\lim_{t\downarrow0}
				\frac{h_{2,\eta_2}(t)}
				{h_{2,\widetilde\eta_2}(t)}
				=
				\lim_{t\downarrow0}
				\frac{
					\Omega_{\widetilde\alpha}
					\{F_{1,\widetilde\eta_1}(t),F_{2,\widetilde\eta_2}(t)\}
				}{
					\Omega_\alpha
					\{F_{1,\eta_1}(t),F_{2,\eta_2}(t)\}
				}
				=1.
			\end{equation*}
			
			The hazard-ratio condition in~\textup{(i)} therefore yields	\(\eta_2=\widetilde\eta_2\).
			Dividing~\eqref{R0-wide} by the common, strictly positive
			hazard function gives
			\[
			\Omega_\alpha\{F_{1,\eta_1}(t),F_{2,\eta_2}(t)\}
			=
			\Omega_{\widetilde\alpha}
			\{F_{1,\widetilde\eta_1}(t),F_{2,\eta_2}(t)\},
			\qquad t>0.
			\]
			
			Condition~\textup{(iv)} therefore yields
			\(\alpha=\widetilde\alpha\), and condition~\textup{(v)} then gives
			\[
			F_{1,\eta_1}(t)
			=
			F_{1,\widetilde\eta_1}(t),
			\qquad t>0.
			\]
			By condition~\textup{(vi)}, identifiability of the distribution of
			\(X_1\) in \(\eta_1\) yields
			\(\eta_1=\widetilde\eta_1\).
			The two parameter vectors now determine the same joint survival
			function \(S_{12}\). Equality of the observable survival functions
			and \eqref{eq:Y-survival} gives
			\[
			S_{12}(t,t)S_3^*(t;p,\eta_3)
			=
			S_{12}(t,t)
			S_3^*(t;\widetilde p,\widetilde\eta_3),
			\qquad t>0.
			\]
			By condition~\textup{(ii)}, \(S_{12}(t,t)>0\); hence
			$
			S_3^*(t;p,\eta_3)
			=
			S_3^*(t;\widetilde p,\widetilde\eta_3).
			$
			Since \(F_3(\,\cdot\,;\eta_3)\) and
			\(F_3(\,\cdot\,;\widetilde\eta_3)\) are proper,
			\eqref{eq:defective-shock-survival} gives
			\[
			1-p
			=
			\lim_{t\to\infty}S_3^*(t;p,\eta_3)
			=
			\lim_{t\to\infty}
			S_3^*(t;\widetilde p,\widetilde\eta_3)
			=
			1-\widetilde p.
			\]
			Thus \(p=\widetilde p\). Because \(p>0\), substituting this equality
			into the two defective survival functions gives
			\[
			S_3(t;\eta_3)
			=
			S_3(t;\widetilde\eta_3),
			\qquad t\geq0.
			\]
			Condition~\textup{(vi)} therefore yields
			\(\eta_3=\widetilde\eta_3\). All components of the two parameter
			vectors agree, and hence \(\theta=\widetilde\theta\).
		\end{proof}

	\section{Proof of Theorem~\ref{thm:copula-identifiability}}\label{app:identifiability-proof}
	\begin{proof}
		\noindent\textbf{ Theorem~\ref{thm:copula-identifiability} (a).} 
		The distribution functions and corresponding hazard functions for the five candidate families of $X_2$ are summarized as follows.
		
		\begin{table}[ht]
			\centering
			\begin{tabular}{lll}
				\hline
				Distribution & Distribution function & Hazard function \\ 
				\hline
				Exponential
				&
				\(F_\lambda(t)=1-\exp(-\lambda t)\)
				&
				\(h_\lambda(t)=\lambda\)
				\\[2.0ex]
				
				Weibull
				&
				\(F_{k,\lambda}(t)=1-\exp(-\lambda t^k)\)
				&
				\(h_{k,\lambda}(t)=k\lambda t^{k-1}\)
				\\[1.0ex]
				
				Log-logistic
				&
				\(\displaystyle
				F_{a,b}(t)=\frac{(t/a)^b}{1+(t/a)^b}
				\)
				&
				\(\displaystyle
				h_{a,b}(t)=
				\frac{ba^{-b}t^{b-1}}
				{1+(t/a)^b}
				\)
				\\[2.0ex]
				
				Log-normal
				&
				\(\displaystyle
				F_{\mu,\sigma}(t)
				=
				\Phi\!\left(\frac{\log t-\mu}{\sigma}\right)
				\)
				&
				\(\displaystyle
				h_{\mu,\sigma}(t)
				=
				\frac{
					\phi\!\left((\log t-\mu)/\sigma\right)}
				{\sigma t
					\left[
					1-\Phi\!\left((\log t-\mu)/\sigma\right)
					\right]}
				\)
				\\[2.0ex]
				
				Gamma
				&
				\(\displaystyle
				F_{a,b}(t)
				=
				1-\frac{\Gamma(a,bt)}{\Gamma(a)}
				\)
				&
				\(\displaystyle
				h_{a,b}(t)
				=
				\frac{b^a t^{a-1}e^{-bt}}
				{\Gamma(a,bt)}
				\)
				\\
				\hline
			\end{tabular}
		\end{table}
		Here, \(t>0\), \(\phi\) and \(\Phi\) denote the standard normal
		density and distribution functions, respectively, and
		\(\Gamma(a,x)\) denotes the upper incomplete gamma function.
		The parameters in the table are local to their respective families.
		
		For each of the five candidate families for \(X_2\),
		\(0<F_{2,\eta_2}(t)<1\) for every finite \(t>0\), and the
		corresponding hazard function is continuous and strictly positive on
		\((0,\infty)\). 
		It remains to verify the hazard-ratio condition in
		condition~\textup{(i)} of Theorem~\ref{thm:identification-conditions}.
		
		\medskip
		\noindent\textbf{(1) Exponential distribution.}
		For \(\lambda>0\),
		\[
		1
		=
		\lim_{t\downarrow0}
		\frac{h_\lambda(t)}
		{h_{\widetilde\lambda}(t)}
		=
		\frac{\lambda}{\widetilde\lambda},
		\]
		which implies \(\lambda=\widetilde\lambda\).
		
		\medskip
		\noindent\textbf{(2) Weibull distribution.}
		For \(k,\lambda>0\),
		\[
		1
		=
		\lim_{t\downarrow0}
		\frac{h_{k,\lambda}(t)}
		{h_{\widetilde k,\widetilde\lambda}(t)}
		=
		\lim_{t\downarrow0}
		\frac{k\lambda}
		{\widetilde k\widetilde\lambda}
		t^{\,k-\widetilde k}.
		\]
		This limit is finite and strictly positive only if
		\(k=\widetilde k\). The limiting constant then equals one only if
		\(\lambda=\widetilde\lambda\).
		
		\medskip
		\noindent\textbf{(3) Log-logistic distribution.}
		For scale \(a>0\) and shape \(b>0\),
		\[
		1
		=
		\lim_{t\downarrow0}
		\frac{h_{a,b}(t)}
		{h_{\widetilde a,\widetilde b}(t)}
		=
		\lim_{t\downarrow0}
		\frac{ba^{-b}}
		{\widetilde b\,\widetilde a^{-\widetilde b}}
		t^{\,b-\widetilde b}
		\frac{1+(t/\widetilde a)^{\widetilde b}}
		{1+(t/a)^b}.
		\]
		Since the last factor tends to one, the limit is finite and strictly
		positive only if \(b=\widetilde b\). The remaining constant equals
		one only if \(a=\widetilde a\).
		
		\medskip
		\noindent\textbf{(4) Log-normal distribution.}
		For \(\mu\in\mathbb R\) and \(\sigma>0\), the survival function tends
		to one as \(t\downarrow0\), so
		\(h_{\mu,\sigma}(t)\sim f_{\mu,\sigma}(t)\). If
		\[
		\lim_{t\downarrow0}
		\frac{h_{\mu,\sigma}(t)}
		{h_{\widetilde\mu,\widetilde\sigma}(t)}
		=1,
		\]
		then
		\[
		\log
		\frac{h_{\mu,\sigma}(t)}
		{h_{\widetilde\mu,\widetilde\sigma}(t)}
		=
		\left(
		\frac{1}{2\widetilde\sigma^2}
		-
		\frac{1}{2\sigma^2}
		\right)(\log t)^2
		+
		\left(
		\frac{\mu}{\sigma^2}
		-
		\frac{\widetilde\mu}{\widetilde\sigma^2}
		\right)\log t
		+
		O(1)
		\longrightarrow 0.
		\]
		Because \(\log t\to-\infty\), the quadratic coefficient must vanish,
		giving \(\sigma=\widetilde\sigma\). The linear coefficient must then
		vanish, giving \(\mu=\widetilde\mu\).
		
		\medskip
		\noindent\textbf{(5) Gamma distribution.}
		For shape \(a>0\) and rate \(b>0\),
		\[
		\frac{h_{a,b}(t)}
		{h_{\widetilde a,\widetilde b}(t)}
		=
		\frac{b^a\Gamma(\widetilde a)}
		{\widetilde b^{\,\widetilde a}\Gamma(a)}
		t^{\,a-\widetilde a}\{1+o(1)\},
		\qquad t\downarrow0.
		\]
		Hence,
		$
		1
		=
		\lim_{t\downarrow0}
		\frac{h_{a,b}(t)}
		{h_{\widetilde a,\widetilde b}(t)}
		$
		is possible only if \(a=\widetilde a\). The remaining constant then
		equals one only if \(b=\widetilde b\).
		
		Thus, for each of the five candidate families, the lower-tail
		hazard-ratio limit in condition~\textup{(i)} identifies the
		corresponding parameter vector. Together with the positivity and
		continuity properties established above, this verifies
		condition~\textup{(i)} of
		Theorem~\ref{thm:identification-conditions}.
	\end{proof}
	
	\begin{proof}
		\noindent\textbf{Theorem~\ref{thm:copula-identifiability} (b).}

		For \(\eta_1\in\Theta_1\) and any \(F_{2,\eta_2}\) specified in
		Theorem~\ref{thm:copula-identifiability}~\textup{(a)}, both marginal distribution functions are
		continuous. The FGM, Frank, \(90^\circ\) rotated Clayton, and
		\(270^\circ\) rotated Clayton copula families are smooth on
		\((0,1)^2\). 
		We verify conditions~\textup{(ii)}--\textup{(v)} of
		Theorem~\ref{thm:identification-conditions} for each copula family
		in turn.
		In the copula calculations below, write
		\(u(t)=F_{1,\eta_1}(t)\) and \(v(t)=F_{2,\eta_2}(t)\).
		We suppress \(t\) in algebraic calculations and retain
		it in explicit limit expressions.
		
		\medskip
		\noindent\textbf{(1) FGM copula.}
		
		The Farlie--Gumbel--Morgenstern (FGM) copula function is given by
		\[
		\mathcal C_\alpha(u,v)
		=
		uv\{1+\alpha(1-u)(1-v)\}.
		\]
		A direct calculation gives
		\(
		S_{12}(t,t)
		=
		(1-u)(1-v)(1+\alpha uv)
		\)
		and
		\begin{equation}\label{eq:fgm-omega}
			\Omega_\alpha(u,v)
			=
			\frac{1-\alpha u(1-2v)}
			{1+\alpha uv}.
		\end{equation}
		Since \(0<u,v<1\) and \(\alpha\in[-1,1]\), we have
		\(1+\alpha uv>0\), including at the boundary values
		\(\alpha=\pm1\). Hence \(S_{12}(t,t)>0\), and
		\eqref{eq:fgm-omega} is continuous along the marginal path,
		verifying condition~\textup{(ii)}. Moreover, as
		\(t\downarrow0\), both \(u(t)\) and \(v(t)\) tend to zero, so
		\[
		\lim_{t\downarrow0}
		\Omega_\alpha
		\{F_{1,\eta_1}(t),F_{2,\eta_2}(t)\}
		=
		1.
		\]
		Thus condition~\textup{(iii)} holds.
		
		To verify condition~\textup{(iv)}, fix
		\(F_{2,\eta_2}\), and let
		\(\eta_1,\widetilde\eta_1\in\Theta_1\). Suppose that
		\[
		\Omega_\alpha
		\{F_{1,\eta_1}(t),F_{2,\eta_2}(t)\}
		=
		\Omega_{\widetilde\alpha}
		\{F_{1,\widetilde\eta_1}(t),F_{2,\eta_2}(t)\},
		\qquad t>0.
		\]
		Substitution into \eqref{eq:fgm-omega} and cross-multiplication
		give
		\[
		\left\{
		\widetilde\alpha F_{1,\widetilde\eta_1}(t)
		-
		\alpha F_{1,\eta_1}(t)
		\right\}
		\{1-F_{2,\eta_2}(t)\}
		=0.
		\]
		
		Since \(F_{2,\eta_2}(t)<1\) for every finite \(t>0\), it follows that
		\( \widetilde\alpha F_{1,\widetilde\eta_1}(t)
		=
		\alpha F_{1,\eta_1}(t)\) for all \(t>0\). 
		The properness of the two first-margin distributions then yields
		\[
		\widetilde\alpha
		=
		\lim_{t\to\infty}
		\widetilde\alpha F_{1,\widetilde\eta_1}(t)
		=
		\lim_{t\to\infty}
		\alpha F_{1,\eta_1}(t)
		=
		\alpha.
		\]
		Thus condition~\textup{(iv)} holds.
		Finally, for fixed \(\alpha\ne0\) and \(v\in(0,1)\),
		differentiation of \eqref{eq:fgm-omega} gives
		\[
		\frac{\partial}{\partial u}\Omega_\alpha(u,v)
		=
		-\frac{\alpha(1-v)}
		{(1+\alpha uv)^2}
		\ne0.
		\]
		Therefore, \(\Omega_\alpha(u,v)\) is strictly monotone in \(u\)
		on \((0,1)\) and hence injective, verifying
		condition~\textup{(v)}.
		
		\medskip
		\noindent\textbf{(2) Frank copula.}
		
		The Frank copula is given by
		\[
		\mathcal C_\alpha(u,v)
		=
		-\frac{1}{\alpha}
		\log\left\{
		1+
		\frac{(e^{-\alpha u}-1)(e^{-\alpha v}-1)}
		{e^{-\alpha}-1}
		\right\}.
		\]
		By radial symmetry, setting \(s=1-u\) and \(w=1-v\) gives
		\begin{equation}\label{eq:frank-omega}
			\Omega_\alpha(1-s,1-w)
			=
			\frac{
				w\mathcal C_{1\mid2,\alpha}(s\mid w)
			}{
				\mathcal C_\alpha(s,w)
			}.
		\end{equation}
		Moreover,
		\(
		S_{12}(t,t)=\mathcal C_\alpha(s,w)>0
		\).
		Define
		$
		z
		=
		1+
		\frac{(e^{-\alpha s}-1)(e^{-\alpha w}-1)}
		{e^{-\alpha}-1}.
		$
		Then \eqref{eq:frank-omega} becomes
		\begin{equation}\label{eq:frank-factor}
			\Omega_\alpha(1-s,1-w)
			=
			\frac{-\alpha we^{-\alpha w}}
			{e^{-\alpha w}-1}
			\frac{z-1}{z\log z},
		\end{equation}
		where
		\(
		g(z)=(z-1)/(z\log z)
		\)
		is extended continuously by \(g(1)=1\).
		The two factors on the right-hand side of
		\eqref{eq:frank-factor} are continuous for \(0<s,w<1\).
		Together with the positivity of \(S_{12}(t,t)\), this verifies
		condition~\textup{(ii)}.
		Equation~\eqref{eq:frank-factor} therefore gives
		$$
		\lim_{t\downarrow0}
		\Omega_\alpha
		\{F_{1, \eta_1}(t),F_{2,\eta_2}(t)\}
		=
		1,
		$$
		so condition~\textup{(iii)} holds.
		
		For condition~\textup{(iv)}, the two factors in
		\eqref{eq:frank-factor} admit smooth extensions to \(w=0\).
		For fixed \(\alpha\ne0\), their second derivatives with respect
		to \(w\) are uniformly bounded for \(s\in[0,1]\) and all
		sufficiently small \(w\geq0\). Taylor's theorem therefore yields
		\begin{equation}\label{eq:frank-expansion}
			\Omega_\alpha(1-s,1-w)
			=
			1-
			\frac{\alpha}{2}
			\frac{e^{-\alpha}-e^{-\alpha s}}
			{e^{-\alpha}-1}\,w
			+
			O(w^2),
		\end{equation}
		where the remainder is uniform in \(s\in[0,1]\).
		Fix the second margin
		\(F_{2,\eta_2}\), and let
		\(\eta_1,\widetilde\eta_1\in\Theta_1\). Suppose that
		$$\Omega_\alpha
		\{F_{1,\eta_1}(t),F_{2,\eta_2}(t)\}
		=
		\Omega_{\widetilde\alpha}
		\{F_{1,\widetilde\eta_1}(t),F_{2,\eta_2}(t)\},\qquad t>0.
		$$
		
		Applying \eqref{eq:frank-expansion} to both sides, subtracting
		one, dividing by \(1-F_{2,\eta_2}(t)>0\), and letting
		\(t\to\infty\) gives
		\[
		-\frac{\alpha}{2}
		=
		\lim_{t\to\infty}
		\frac{
			\Omega_\alpha\{F_{1, \eta_1}(t),F_{2,\eta_2}(t)\}-1
		}{
			1-F_{2,\eta_2}(t)
		}
		=
		\lim_{t\to\infty}
		\frac{
			\Omega_{\widetilde\alpha}
			\{F_{1,\widetilde\eta_1}(t),F_{2,\eta_2}(t)\}-1
		}{
			1-F_{2,\eta_2}(t)
		}
		=
		-\frac{\widetilde\alpha}{2}.
		\]
		Hence \(\alpha=\widetilde\alpha\), establishing
		condition~\textup{(iv)}.

		Finally, the first factor in \eqref{eq:frank-factor} is positive
		and independent of \(s\), whereas
		\begin{equation}\label{eq:frank-g-derivative}
			g'(z)
			=
			\frac{\log z-z+1}{(z\log z)^2}
			<0,
			\qquad z>0,\quad z\ne1.
		\end{equation}
		For fixed \(\alpha\ne0\) and \(w\in(0,1)\),
		\begin{equation}\label{eq:frank-z-derivative}
			\frac{\partial z}{\partial s}
			=
			\frac{
				-\alpha e^{-\alpha s}(e^{-\alpha w}-1)
			}{
				e^{-\alpha}-1
			}
			\ne0.
		\end{equation}
		\eqref{eq:frank-g-derivative}
		and~\eqref{eq:frank-z-derivative} show that, for fixed
		\(\alpha\ne0\) and \(v\in(0,1)\),
		\(\Omega_\alpha(u,v)\) is strictly monotone in \(u\) and hence
		injective, verifying condition~\textup{(v)}.
		
		\medskip
		\noindent\textbf{(3) 90$^\circ$ and 270$^\circ$ rotated Clayton copulas.}
		
		For $\alpha>0$, let $K_\alpha$ denote the standard Clayton copula.
		The two rotations considered here are defined by
		\begin{equation}
			\begin{aligned}
				K_\alpha(u,v)
				&=(u^{-\alpha}+v^{-\alpha}-1)^{-1/\alpha},\\
				\mathcal C_\alpha^{90}(u,v)
				&=v-K_\alpha(1-u,v),\\
				\mathcal C_\alpha^{270}(u,v)
				&=u-K_\alpha(u,1-v),
				\qquad 0<u,v<1.
			\end{aligned}
			\label{eq:clayton-rotations}
		\end{equation}

		\smallskip
		\noindent\textbf{\textit{The $90^\circ$ rotated Clayton copula.}}
		Let \(s=1-u\) and write
		\[
		r_1=r_1(u,v)
		=
		\frac{K_\alpha(s,v)}{s}
		=
		\{1+s^\alpha(v^{-\alpha}-1)\}^{-1/\alpha}.
		\]
		For \(0<u,v<1\), we have \(0<r_1<1\). Set
		\(
		B_\alpha(x)=x(1-x^\alpha)/(1-x)
		\)
		for \(0<x<1\).
		A direct calculation gives
		\(S_{12}(t,t)=s(1-r_1)>0\), and
		\begin{equation}\label{eq:clayton90-omega}
			\Omega_\alpha^{90}(u,v)
			=
			\frac{1-v}{v(1-v^\alpha)}B_\alpha(r_1).
		\end{equation}
		Since \(r_1\) and \(B_\alpha\) are continuous on their respective
		domains, the preceding positivity result and
		\eqref{eq:clayton90-omega} verify condition~\textup{(ii)}.
		
		For condition~\textup{(iii)}, along the marginal path write
		\(s(t)=1-u(t)\) and
		\(r_1(t)=r_1\{u(t),v(t)\}\). Then
		\[
		\lim_{t\downarrow0}\frac{r_1(t)}{v(t)}
		=
		\lim_{t\downarrow0}
		\left[
		v(t)^\alpha+s(t)^\alpha
		\{1-v(t)^\alpha\}
		\right]^{-1/\alpha}
		=1.
		\]
		Together with \(v(t)\to0\), this implies \(r_1(t)\to0\).
		It therefore follows from \eqref{eq:clayton90-omega} that
		\[
		\lim_{t\downarrow0}
		\Omega_\alpha^{90}\{u(t),v(t)\}
		=
		\lim_{t\downarrow0}
		\left\{
		\frac{1-v(t)}{1-v(t)^\alpha}
		\frac{r_1(t)}{v(t)}
		\frac{1-r_1(t)^\alpha}{1-r_1(t)}
		\right\} 
		=1,
		\]
		which verifies condition~\textup{(iii)}.
		
		For condition~\textup{(iv)}, successive Taylor expansions,
		together with the smooth extension
		\(B_\alpha(1)=\alpha\), give
		\(
		1-r_1(t)
		=
		s(t)^\alpha\{1-v(t)\}\{1+o(1)\}
		=
		o\{1-v(t)\}
		\).
		It then follows from \eqref{eq:clayton90-omega} that
		\begin{equation}\label{eq:clayton90-tail}
			\Omega_\alpha^{90}\{u(t),v(t)\}
			=
			1+\frac{\alpha+1}{2}\{1-v(t)\}
			+o\{1-v(t)\},
			\qquad t\to\infty.
		\end{equation}
		Now fix the second margin \(F_{2,\eta_2}\), and let
		\(\eta_1,\widetilde\eta_1\in\Theta_1\). Suppose that
		\[
		\Omega_\alpha^{90}
		\{F_{1,\eta_1}(t),F_{2,\eta_2}(t)\}
		=
		\Omega_{\widetilde\alpha}^{90}
		\{F_{1,\widetilde\eta_1}(t),F_{2,\eta_2}(t)\},
		\qquad t>0.
		\]
		Applying \eqref{eq:clayton90-tail} to the two sides gives
		\[
		\frac{\alpha+1}{2}
		=
		\lim_{t\to\infty}
		\frac{
			\Omega_\alpha^{90}
			\{F_{1, \eta_1}(t),F_{2,\eta_2}(t)\}-1
		}{
			1-F_{2,\eta_2}(t)
		} 
		=
		\lim_{t\to\infty}
		\frac{
			\Omega_{\widetilde\alpha}^{90}
			\{F_{1,\widetilde\eta_1}(t),F_{2,\eta_2}(t)\}-1
		}{
			1-F_{2,\eta_2}(t)
		}
		=
		\frac{\widetilde\alpha+1}{2}.
		\]
		Thus \(\alpha=\widetilde\alpha\), establishing
		condition~\textup{(iv)}.
		
		Finally, fix \(\alpha>0\) and \(v\in(0,1)\).
		The factor
		\((1-v)/\{v(1-v^\alpha)\}\) in
		\eqref{eq:clayton90-omega} is positive and independent of \(u\),
		and \(r_1\) is strictly increasing in \(u\). Moreover,
		\[
		B_\alpha'(x)
		=
		\frac{1-(\alpha+1)x^\alpha+\alpha x^{\alpha+1}}
		{(1-x)^2}
		>0,
		\qquad 0<x<1,
		\]
		where the inequality follows because the numerator is strictly
		decreasing on \((0,1)\) and vanishes at \(x=1\).
		Thus \(B_\alpha(r_1)\) is strictly increasing in \(u\).
		Since \(\Omega_\alpha^{90}(u,v)\) is a positive constant multiple
		of \(B_\alpha(r_1)\) for fixed \(v\), it is also strictly increasing
		in \(u\) and hence injective. This verifies
		condition~\textup{(v)}.

		\smallskip
		\noindent{\bf \emph{The $270^\circ$  rotated Clayton copula.}}
		
		Let \(w=1-v\) and write
		\[
		r_2=r_2(u,v)
		=
		\frac{K_\alpha(u,w)}{w}
		=
		\{1+w^\alpha(u^{-\alpha}-1)\}^{-1/\alpha}.
		\]
		For \(0<u,v<1\), we have \(0<r_2<1\).
		A direct calculation gives
		\(S_{12}(t,t)=w(1-r_2)>0\) and
		\begin{equation}\label{eq:clayton270-omega}
			\Omega_\alpha^{270}(u,v)
			=
			\frac{1-r_2^{\alpha+1}}{1-r_2}
			=
			1+B_\alpha(r_2).
		\end{equation}
		Since \(r_2\) and \(B_\alpha\) are continuous on their respective
		domains, the preceding positivity result and
		\eqref{eq:clayton270-omega} verify condition~\textup{(ii)}.
		\eqref{eq:clayton270-omega} gives
		\[
		\lim_{t\downarrow0}
		\Omega_\alpha^{270}\{u(t),v(t)\}
		=
		1,
		\]
		verifying condition~\textup{(iii)}.
		
		To verify condition~\textup{(iv)}, fix the second margin
		\(F_{2,\eta_2}\), and let \(\eta_1,\widetilde\eta_1\in\Theta_1\).
		Suppose that
		\[
		\Omega_\alpha^{270}
		\{F_{1,\eta_1}(t),F_{2,\eta_2}(t)\}
		=
		\Omega_{\widetilde\alpha}^{270}
		\{F_{1,\widetilde\eta_1}(t),F_{2,\eta_2}(t)\},
		\qquad t>0.
		\]
		Using the continuous extension
		\(B_\alpha(1)=\alpha\), the assumed equality and
		\eqref{eq:clayton270-omega} yield
		\[
		1+\alpha
		=
		\lim_{t\to\infty}
		\Omega_\alpha^{270}\{F_{1,\eta_1}(t),F_{2,\eta_2}(t)\}
		=
		\lim_{t\to\infty}
		\Omega_{\widetilde\alpha}^{270}
		\{F_{1,\widetilde\eta_1}(t),F_{2,\eta_2}(t)\}
		=
		1+\widetilde\alpha.
		\]
		Thus \(\alpha=\widetilde\alpha\), establishing
		condition~\textup{(iv)}.
		
		Finally, fix \(\alpha>0\) and \(v\in(0,1)\).
		Because \(r_2(u,v)\) is strictly increasing in \(u\), the strict
		monotonicity of \(B_\alpha\) on \((0,1)\), together with
		\eqref{eq:clayton270-omega}, shows that
		\(\Omega_\alpha^{270}(u,v)\) is strictly increasing in \(u\) and
		hence injective. This verifies condition~\textup{(v)}.

	\end{proof}

\end{appendix}

\newpage
\bibliography{Chen_reference}

\end{document}